\documentclass[a4paper,11pt]{article}
\usepackage{jheppub2}
\usepackage{mathtools}
\usepackage{booktabs,enumitem,xcolor}
\usepackage[export]{adjustbox}
\usepackage{cleveref}

\newcommand{\N}{\mathcal N}
\newcommand{\bth}{\bar\theta}
\newcommand{\eb}{\bar\epsilon}
\newcommand{\Ib}{\bar I}
\newcommand{\Mb}{\overline{M}}
\newcommand{\vr}{\vec r}
\newcommand{\dd}{\mathrm d}
\newcommand{\Sint}{S_{\rm int}}
\newcommand{\rh}{\hat r}

\usepackage{microtype}
\usepackage{amsmath,amssymb,amsfonts,bm}
\usepackage{graphicx}
\usepackage[dvipsnames]{xcolor}
\usepackage{array}
\setlist[itemize,1]{label=$\bullet$}

\newcommand{\cD}{\mathcal{D}}
\newcommand{\bcD}{\bar{\mathcal{D}}}
\newcommand{\R}{\mathbb{R}}
\newcommand{\IIb}{[I\bar I]}
\newcommand{\topc}[1]{\big[#1\big]_{\rm top}}
\newcommand{\ad}{\mathrm{ad}}
\newcommand{\sech}{\,{\rm sech}}

\usepackage{slashed}
\usepackage{multirow}

\newcommand{\PM}[1]{{\color{magenta}[PM: #1]\color{magenta}}}
\DeclareRobustCommand{\new}[1]{{\leavevmode\color{magenta}#1}}

\title{Monopoles, bions and confinement on $\mathbb R^3\times S^1$: supersymmetric quasi-moduli}
\author{Tolga Domurcukg\"ul,}
\author{Pronobesh Maity,}
\author{Mithat \"Unsal}
\author{and Qusai Yousef}
\affiliation{Department of Physics, North Carolina State University, Raleigh, NC 27695, USA}
\emailAdd{tdomurc@ncsu.edu}
\emailAdd{pmaity@ncsu.edu}
\emailAdd{unsal.mithat@gmail.com}
\emailAdd{qmyousef@ncsu.edu}

\abstract{Pure $\N=1,2,4$ super Yang--Mills (SYM) theories and non-supersymmetric QCD with massless adjoint fermions, QCD(adj), on $\mathbb R^3\times S^1$ with periodic fermions share the same classical monopole solutions at fixed gauge holonomy and vanishing additional scalar expectation values. Yet, in the controlled small-circle regime, $\N=1$ SYM and QCD(adj) generate a dual-photon potential and confine, while $\N=2,4$ SYM do not. We explain this distinction through the leading magnetic-bion amplitude. Its classical Coulomb weight is multiplied by a prefactor obtained by saturating the fermion zero modes. Exchange of their long-range Cartan components gives a positive contribution, the only leading saturation channel in $\N=1$ SYM and QCD(adj). In $\N=2$, Yukawa couplings convert core-localized charged zero-mode components into dipole sources for the massless Cartan scalar. Fermionic, mixed, and scalar contributions cancel after separation integration. Exchanges of the full $\N=4$ monopole supermultiplet produce the analogous cancellation. Supersymmetric quasi-moduli integration generates these prefactors directly and organizes the leading SYM kernels into total derivatives. In the decoupling regime, an adjoint mass saturates the additional $\N=2$ zero modes, leaving a nonzero $\N=1$ amplitude. We first illustrate the mechanism in $\N=1,2$ supersymmetric quantum mechanics, where the same classical instanton is present but the bion amplitude generates a positive ground-state energy in $\N=1$ and vanishes in $\N=2$.}


\begin{document}
\maketitle
\setlength{\parskip}{2mm plus 1pt minus 1pt}

\section{Introduction}
\label{sec:intro}

The existence of monopole-instantons in gauge theories on $\mathbb R^3\times S^1_L$ \cite{KvB98,LL98,LY97} does not determine whether the theory confines. A sharp comparison is provided by pure $\N=1,2,4$ super Yang--Mills (SYM) theories and QCD with $1\leq n_f\leq5$ massless adjoint Weyl fermions, denoted QCD(adj). The $n_f=1$ theory is $\N=1$ SYM, the only QCD-like (without elementary scalars) supersymmetric theory. We impose periodic boundary conditions (PBC) on the fermions and work in the weakly coupled small-circle regime. At matched coupling and fixed center-symmetric holonomy, with the additional scalar expectation values set to zero, these theories share the same classical gauge-field and holonomy monopole saddles. Their fundamental monopoles carry $2\N$ fermion zero modes in SYM and $2n_f$ in QCD(adj) \cite{NyeSinger00,PU08,BNvB03}, so the counts agree whenever $n_f=\N$.

In $\N=1$ SYM, the two zero modes allow a monopole to generate a superpotential for the light Coulomb-branch multiplets \cite{AHW82,SW96,DHKM}; earlier work on such monopole and instanton effects \cite{AHISS97,DHK00,DK99,ADS84,Cordes86,ACML15,CSTW17,CMST17,CRS19,CCRST11} motivates the present analysis. In $\N=2,4$ SYM the additional zero modes forbid this term, and the Coulomb branch survives \cite{SW96}. QCD(adj), including $\N=1$ SYM, nevertheless confines: magnetic bions, correlated monopole--anti-monopole pairs with nonzero net magnetic charge and zero topological charge, generate a dual-photon potential \cite{Unsal07,Unsal08,AP11}. Counting zero modes on single monopoles cannot explain the difference, because the constituent modes can be contracted within a correlated pair.

The $\N=2$/QCD(adj) contrast and the possible role of the additional massless scalars were already identified in \cite[Sec.~4.2, footnote~19]{PU11}. Two-flavor $SU(2)$ QCD(adj) has since been studied on the small circle \cite{AP18} and, through a supersymmetry-breaking deformation of $\N=2$ SYM, on $\mathbb R^4$ \cite{CD18}. We ask:
\begin{itemize}
 \item How does the difference between these theories arise in the microscopic monopole--anti-monopole amplitudes?
 \item Can the vanishing magnetic-bion contribution in $\N=2,4$ SYM and the nonzero contribution in $\N=1$ SYM and QCD(adj) be derived by a controlled treatment of the exchange channels and quasi-zero-mode integrals, using semiclassical methods applicable to both supersymmetric and non-supersymmetric theories?
\end{itemize}

We address these questions by computing the fields sourced by constituent zero modes, the exchanges that saturate them, and the integral over the relative separation. QCD(adj) provides the simplest case. It has no additional noncompact adjoint scalars and no associated scalar Yukawa couplings, so its leading magnetic-bion amplitude contains only the $2n_f$-fermion-exchange channel. This channel gives a nonzero amplitude, generating a mass gap in the gauge sector and confinement of external probes of nonzero $N$-ality \cite{Unsal07,Unsal08,AP11}.

Our result is a microscopic account of how the zero-mode-saturating prefactor changes this answer in extended SYM (Table~\ref{tab:summary}). The classical Coulomb weight is common to all channels within each theory; the exchanged fields determine the prefactor multiplying it. In $\N=2$, the fermionic, mixed, and scalar channels integrate in the ratio $1:-2:1$. In $\N=4$, the superpartner fields extend through the full multiplet, and fifteen exchange diagrams, grouped into seven classes by line number, again integrate to zero. The vanishing concerns the integrated coefficient of the bosonic potential, while the fixed-separation kernel is generally nonzero. The corresponding neutral-bion contribution also vanishes, with its attractive quasi-zero-mode integral defined by the appropriate analytic continuation or complex integration cycle (Section~\ref{sec:n1sym}). Matching zero-mode counts alone is insufficient; the interactions that saturate the modes determine the result.

\begin{table}[t]
\centering\small
\renewcommand{\arraystretch}{1.25}
\begin{tabular}{@{}lccc>{$}r<{$}@{}>{${}}l<{$}@{}}
\toprule
Theory & Zero modes & Super-separation & Bosonic QZM & \multicolumn{2}{c}{Amplitude} \\
& per instanton & & kernel & \multicolumn{2}{c}{} \\
\midrule
$\N=1$ SQM & $1$ & $\tau-2\theta\bth$ & $-2\,\partial_\tau e^{-\Sint}$ & [I\Ib] & \propto e^{-2S_I} \\
$\N=2$ SQM & $2$ & $\tau-2\theta^A\bth_A$ & $4\,\partial_\tau^2 e^{-\Sint}$ & [I\Ib] & =0 \\
\midrule
$\N=1$ SYM & $2$ & $\vr+\theta\vec\sigma\bth$ & $\nabla^2 e^{-V}$ & [M_1\Mb_2] & \propto e^{-2S_0} \\
$\N=2$ SYM & $4$ & $\vr+\theta^A\vec\sigma\bth_A$ & $(\nabla^2)^2 e^{-V}$ & [M_1\Mb_2] & =0 \\
$\N=4$ SYM & $8$ & $\vr+\theta^A\vec\sigma\bth_A$ & $(\nabla^2)^4 e^{-V}$ & [M_1\Mb_2] & =0 \\
QCD(adj) & $2n_f$ & --- & $\propto r^{-4n_f}e^{-V}$ & [M_1\Mb_2] & \propto e^{-2S_0} \\
\bottomrule
\end{tabular}
\caption{Summary of the six cases; $V(r)=c/r$ is the leading magnetic-bion interaction.}
\label{tab:summary}
\end{table}

\subsection{Supersymmetric quasi-moduli}
\label{sec:intro-prescription}

For an instanton--anti-instanton pair, the separation is a quasi-zero mode (QZM): the interaction lifts it, so it is not a zero mode, but it remains parametrically softer than the Gaussian fluctuation modes, and its integral must be done exactly. In a bosonic theory, for example quantum mechanics on a Euclidean time circle of length $\beta$, the two-event sector of the partition function and the resulting free energy take the form
\begin{equation}
 Z_2\sim e^{-2S_0}\big[\beta^2+\beta\,I_{\rm qzm}\big],
 \qquad
 \frac{\log Z}{\beta}\sim e^{-S_0}+I_{\rm qzm}\,e^{-2S_0}+\dots,
 \label{eq:intro-cluster}
\end{equation}
with $S_0$ the instanton action and $I_{\rm qzm}\propto\log S_0+O(1)$. In the language of statistical mechanics, $Z_2$ has an uncorrelated part, which grows as $\beta^2$, and a correlated part, which grows as $\beta$ \cite{Behtash18,PU22cluster}. In $\log Z$ the uncorrelated part exponentiates the dilute gas of single events, the first term, while the correlated part gives the two-cluster term. 
In supersymmetric theories single instantons are still present, but their fermion zero modes must be saturated, so they contribute to amplitudes with fermion insertions; in $\N=1$ SYM, for example, they generate the superpotential. They do not contribute to the vacuum energy or to the bosonic potential. The first possible contribution to these is at the two-cluster order: the bion amplitude, given by the QZM integral, now including the fermionic quasi-moduli.

After factoring out the center and separation-independent constituent factors, the starting point is the bosonic QZM integral
\begin{equation}
 \mathcal I_{\rm bos}=\int_{\mathcal J}\dd\mu_B(r)\,e^{-V(r)},
 \label{eq:intro-bosonic-qzm}
\end{equation}
where $r$ is the separation, $V(r)$ the classical interaction, $\dd\mu_B$ the bosonic QZM measure and $\mathcal J$ the integration cycle. Its connected part is $I_{\rm qzm}$, the two-cluster coefficient.

In supersymmetric theories, the relative separation and the fermionic collective coordinates combine into an invariant super-separation. For the leading translational kernels of the compactified gauge theories considered here, $\dd\mu_B=\dd^3r$, $r=|\vr|$, and, in geometric normalization,
\begin{equation}
 \vr_s=\vr+\sum_{A=1}^{\N}\theta^A\vec\sigma\bth_A,
 \qquad \N=1,2,4.
 \label{eq:intro-super-separation}
\end{equation}
The odd coordinates describe the constituent fermion zero modes. The prescription is to replace $V(r)$ by $V(|\vr_s|)$ and integrate over both the bosonic and fermionic quasi-moduli:
\begin{equation}
 \int_{\mathcal J}\dd^3r\,\dd^{2\N}\theta\,\dd^{2\N}\bth\;
 e^{-V(|\vr_s|)}
 =\int_{\mathcal J}\dd^3r\,(\nabla^2)^{\N}e^{-V(r)}.
 \label{eq:intro-master}
\end{equation}
The nilpotent dependence generates the zero-mode-saturating prefactor multiplying the classical weight. The full kernel is thereby organized into a total derivative. For the leading repulsive Coulomb interaction $V=c/r$, $c>0$, the $\N=1$ separation integral is nonzero, while the $\N=2,4$ integrals vanish. Theory-dependent constituent measures and collective-coordinate Jacobians supply the overall normalization. Supersymmetric instanton collective coordinates were developed in \cite{NSVZ85}; for multi-instantons in $\N=1,2,4$ theories the measure is fixed by supersymmetry together with clustering at large separation \cite{DKM98,DHKM98}, and the subject is reviewed in \cite{DHKM02}. Yung extended the construction to instanton--anti-instanton quasi-moduli and showed that in supersymmetric QCD the molecule reproduces the scalar potential of the Affleck--Dine--Seiberg superpotential \cite{Yung88,Yung97}. For applications of QZM integration in quantum mechanics and quantum field theory, see \cite{Bogomolny,ZJ,BY1,AKOSW99,DU14,MNS15b,KR91,Unsal07,AP11,AU12,AU12prl,PSU12,PSU13,APT14,MK14,DU12,CDU15,MNS14,MNS15a,Nitta15,FKMNS16,FKMNS19}.

\subsection{Component method}
\label{sec:intro-components}

The component method computes the same amplitude directly from the monopole background and the microscopic action. One first determines normalized fermion zero modes for each constituent, separating their long-range Cartan components from the charged components localized in the core. The Cartan tails can be contracted between the two events. In extended SYM, Yukawa and gauge vertices turn the charged core components into sources for additional neutral fields, whose propagation supplies further zero-mode-saturating channels. In $\N=2$, these are scalar dipole fields; in $\N=4$, the construction extends through the full monopole supermultiplet. Monopole-superpartner dipole fields were studied in \cite{KN99}.

The calculation consists of solving for these sourced fields, evaluating their pairings between the cores, and summing the contractions that saturate all constituent zero modes. Their prefactors multiply the common classical weight $e^{-V(r)}$, which is then integrated over the relative quasi-moduli. The calculation is more cumbersome than the supersymmetric prescription, but identifies the physical origin of each channel and fixes its relative normalization independently. It applies to both supersymmetric theories and QCD(adj). The detailed SQM overlap and monopole source calculations are collected in Appendices~\ref{app:Sint}, \ref{app:monopole-sources} and \ref{app:n4-components}.

We begin with the simplest examples in $\N=1,2$ supersymmetric quantum mechanics (SQM), revisiting the nonzero molecular contribution of Balitsky and Yung \cite{BY1,BY2} and the cancellation found in \cite{BPSU15}. We then apply the two methods to gauge theories on $\mathbb R^3\times S^1$.

\section{\texorpdfstring{$\N=1$}{N=1} SQM: the simplest example}
\label{sec:N1QM}

SQM illustrates the construction with a single separation quasi-modulus. We use $\N=1,2$ to denote two and four real supercharges, respectively. The two-supercharge double well has Euclidean action
\begin{equation}
\begin{aligned}
S&=\frac1g\int\dd t\,
 \left[\dot\phi^2+W'(\phi)^2
 +2\bar\psi\dot\psi+2W''(\phi)\bar\psi\psi\right],\\
W(\phi)&=\frac13\phi^3-a^2\phi.
\end{aligned}
\label{eq:L}
\end{equation}
Here $g,a>0$, and $\psi,\bar\psi$ are independent Euclidean Grassmann fields. The fluctuation mass is $\omega=2a$, and $g/\omega^3\ll1$ is the semiclassical regime.

The classical instanton is the same as in the bosonic theory and has an exact position zero mode $t_1$. A superposition of an instanton and an anti-instanton at finite separation is not an exact saddle: the classical pair sector has a critical point at infinite separation \cite{Behtash18}. The action remains independent of the common center $T=(t_1+t_2)/2$, while the separation $\tau=t_2-t_1$ is weakly lifted. At large separation this quasi-zero mode (QZM) is parametrically softer than the ordinary fluctuation modes. Its integral must be evaluated without a Gaussian expansion, together with the fermionic collective-coordinate integral; below we perform it exactly for the leading dilute kernel \cite{BY1,Bogomolny,ZJ,BPSU15,Behtash18}.

We take the familiar bosonic interaction as input. For $\omega\tau\gg1$,
\begin{equation}
S[\phi]=2S_I+\Sint(\tau),\qquad
S_I=\frac{\omega^3}{3g},\qquad
\Sint(\tau)=-\frac{4\omega^3}{g}e^{-\omega\tau}
            =-12S_Ie^{-\omega\tau},
\label{eq:Sint}
\end{equation}
to leading dilute order. The instanton profiles and the sum-ansatz check of this interaction are collected in Appendix~\ref{app:Sint} \cite{Manton:1978gf,Manton:2004tk}.

Each constituent has one fermionic collective coordinate, $\bth$ on $I$ and $\theta$ on $\Ib$, normalized to shift with unit coefficient under the corresponding broken supersymmetry. The invariant separation is
\begin{equation}
\tau_s=\tau-2\theta\bth,
\qquad\delta_\epsilon\tau_s=\delta_{\eb}\tau_s=0.
\label{eq:taus}
\end{equation}
The transformation laws are derived in Appendix~\ref{app:sqm-superseparation}. This is the one-dimensional version of Yung's supersymmetric chiral--anti-chiral interval \cite{Yung88}. The prescription is simple: replace $\tau$ by $\tau_s$ in the classical interaction, then integrate over the fermionic collective coordinates. The first step gives
\begin{equation}
\Sint(\tau)\ \longrightarrow\ \Sint(\tau_s)
 =\Sint(\tau)+2\bth\theta\,\Sint'(\tau),
\qquad S_{\rm eff}=2S_I+\Sint(\tau_s).
\label{eq:Seff}
\end{equation}
Thus the classical force fixes the fermion bilinear. The nilpotent expansion is exact for the chosen $\Sint$; the dilute approximation enters through \eqref{eq:Sint}.

\begin{figure}[!ht]
\centering
\begin{adjustbox}{max width=\textwidth}
\includegraphics[page=1]{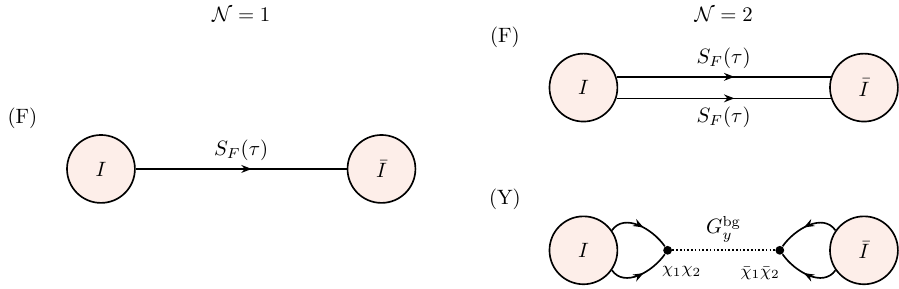}
\end{adjustbox}
\caption{The instanton--anti-instanton molecule in SQM. For $\N=1$, one fermion line saturates the two constituent zero modes. For $\N=2$, saturation occurs through two fermion lines (F), or one scalar line between Yukawa sources (Y). The fermion lines carry the oriented kernel $S_F$; $G_y^{\rm bg}$ is the scalar propagator in the constituent background. After core matching, the two $\N=2$ channels give $\mathcal P_F\propto S_F^2$ and $\mathcal P_Y\propto G_y^{(0)}$, whose QZM integrals cancel \cite{BPSU15}.}
\label{fig:qmdiagrams}
\end{figure}

With $\int\dd\bth\,\dd\theta\,\theta\bth=1$, the combined bosonic and fermionic QZM integral reduces to
\begin{equation}
\begin{aligned}
\int_{\mathcal J}\dd\tau\,\dd\bth\,\dd\theta\;e^{-\Sint(\tau_s)}
 &=2\int_{\mathcal J}\dd\tau\,\Sint'e^{-\Sint}\\
 &=-2\int_{\mathcal J}\dd\tau\,\partial_\tau e^{-\Sint(\tau)}.
\end{aligned}
\label{eq:berezin1}
\end{equation}
Here $\mathcal J$ is the separation cycle specified below. The total-derivative integrand has a direct propagator interpretation. In the ordered sector $\tau>0$, write the decaying, oriented component of the canonically normalized Euclidean fermion propagator as $S_F(\tau)=e^{-\omega\tau}$. To leading dilute order, the fermion line between normalized constituent zero modes is
\begin{equation}
\varepsilon(\tau)=6\omega S_F(\tau)
 =\frac{\Sint'(\tau)}{2S_I},
\qquad
\Sint'(\tau)=\frac{4\omega^4}{g}S_F(\tau).
\label{eq:sqm-fermion-propagator}
\end{equation}
The factor $6\omega$ is fixed by the zero-mode tails; Appendix~\ref{app:Sint} derives this matching and specifies the fermion-line orientation. Thus \eqref{eq:berezin1} is the single fermion-exchange channel, including its core residues and collective-coordinate normalization, shown in Fig.~\ref{fig:qmdiagrams}.

After integrating over the common center and using normalized zero-mode coordinates, the connected contribution per unit Euclidean time is
\begin{equation}
\frac{(\log Z)_{I\Ib}}\beta
 =\mathcal K e^{-2S_I}
   \int_{\mathcal J}\dd\tau\,\varepsilon(\tau)e^{-\Sint(\tau)}
 =-\frac{\mathcal K}{2S_I}e^{-2S_I}
   \Big[e^{-\Sint}\Big]_{\partial\mathcal J}.
\label{eq:ZIIb}
\end{equation}
Here $\mathcal K>0$ collects the remaining constituent measures, determinants and Jacobians in the chosen orientation; its absolute value is not fixed by the separation integral alone.

The attractive channel is evaluated on the complete QZM thimble attached to the classical critical point at infinity \cite{BY1,BY2,Bogomolny,ZJ,Behtash15a,Behtash15b,Behtash18}. In the infinite-time limit, a representative for the leading kernel is $\mathcal J:\tau=s+i\pi/\omega$, oriented toward increasing $s\in\mathbb R$. The weight $e^{-\Sint}$ runs from zero to one, while the continued one-fermion exchange carries $e^{i\pi}=-1$. The thimble is determined by the classical action; the fermion overlap is integrated as a prefactor. The negative connected contribution to $\log Z$ gives the positive energy shift
\begin{equation}
E_0\propto-e^{-2S_I}e^{i\pi}=e^{-2S_I}>0,
\label{eq:sqm-positive-energy}
\end{equation}
reproducing the Balitsky--Yung result \cite{BY1,BY2} and its hidden-topological-angle interpretation \cite{Behtash15a,Behtash15b}. The phase is already contained in the QZM integral. Supersymmetry is broken even though both classical vacua have zero energy to all perturbative orders \cite{Witten81}. Complex saddles with hidden topological angle $\pi$ account for the ground-state energy of supersymmetric quantum mechanics more generally \cite{BDSSU16,DU16}. The multi-bion trans-series of its near-supersymmetric deformations has been obtained to all orders \cite{FKMNS17a,FKMNS17b}, and its quasi-exactly solvable deformations have been analyzed in \cite{KSTU18}.

\section{\texorpdfstring{$\N=2$}{N=2} SQM: two channels}
\label{sec:N2QM}

The four-supercharge model has a complex coordinate $z=x+iy$, two complex fermions and bosonic action
\begin{equation}
S_B=\frac1g\int\dd t\left[|\dot z|^2+|W'(z)|^2\right],
\qquad W(z)=\frac13z^3-a^2z.
\label{eq:sqm-extended-bosonic}
\end{equation}
We use the component conventions of \cite{BPSU15}, given in Appendix~\ref{app:sqm-component}. On $y=0$ the bosonic action coincides with that of Section~\ref{sec:N1QM}, so the real instanton, its action and the leading classical interaction \eqref{eq:Sint} are unchanged. The additional coordinate $y$ supplies a second exchange channel.

Each constituent now has two fermionic collective coordinates. In the leading representation for separated constituents, the invariant separation is $\tau_s=\tau-2\theta^A\bth_A$, with $A=1,2$ summed. Applying the same prescription, with $\int\dd^2\bth\,\dd^2\theta\;\theta^1\bth_1\theta^2\bth_2=1$, gives
\begin{equation}
\begin{aligned}
\int_{\mathcal J}\dd\tau\,\dd^2\bth\,\dd^2\theta\;e^{-\Sint(\tau_s)}
 &=4\int_{\mathcal J}\dd\tau\,\partial_\tau^2e^{-\Sint(\tau)}\\
 &=4\int_{\mathcal J}\dd\tau\,\big[(\Sint')^2-\Sint''\big]e^{-\Sint}.
\end{aligned}
\label{eq:berezin2}
\end{equation}

\subsection*{Fermion and scalar propagators}
\label{sec:qmshort}
The two terms have a direct exchange interpretation. Two fermion lines saturate the four constituent zero modes. Alternatively, a Yukawa vertex at each core absorbs its two modes and the vertices exchange $y$. For the ordered separation $\tau>0$, the vacuum propagators are
\begin{equation}
S_F(\tau)=e^{-\omega\tau},\qquad
G_y^{(0)}(\tau)=\langle y(\tau)y(0)\rangle_{\rm vac}
 =\frac{g}{4\omega}e^{-\omega\tau}.
\label{eq:sqm-vacuum-propagators}
\end{equation}
Here $S_F$ is the canonical oriented fermion kernel defined above, while $G_y^{(0)}$ includes the scalar action normalization. At leading dilute order, matching to the constituent cores fixes the exchange prefactors in the normalized zero-mode basis:
\begin{equation}
\mathcal P_F=(6\omega)^2S_F(\tau)^2,
\qquad
\mathcal P_Y=6^2G_y^{(0)}(\tau).
\label{eq:sqm-channel-prefactors}
\end{equation}
The scalar coefficient includes the propagation through each core. Appendix~\ref{app:sqm-component} derives it using the background propagator before matching to $G_y^{(0)}$ in the vacuum region between the constituents.

With the common constituent measure suppressed, both channels are integrated on the same complete QZM cycle $\mathcal J:\tau=s+i\pi/\omega$, $s\in\mathbb R$, used in Section~\ref{sec:N1QM}. Their sum is
\begin{equation}
\begin{split}
&\int_{\mathcal J}\dd\tau\,
 \left[(6\omega)^2S_F(\tau)^2+6^2G_y^{(0)}(\tau)\right]e^{-\Sint(\tau)}
 \\
 &\qquad=\frac1{4S_I^2}\int_{\mathcal J}\dd\tau\,
        \partial_\tau^2e^{-\Sint(\tau)}
 =\frac1{4S_I^2}
   \Big[-\Sint'e^{-\Sint}\Big]_{\partial\mathcal J}=0.
\end{split}
\label{eq:sqm-channel-cancellation}
\end{equation}
Equation~\eqref{eq:sqm-channel-cancellation} exhibits the content of supersymmetric quasi-moduli integration: at leading dilute order, it generates the fermion- and scalar-exchange channels with their required relative normalization and organizes their sum into a total derivative. The component calculation identifies the physical processes encoded in this compact expression.

The primitive vanishes at both ends: the force vanishes at infinite separation, and the exponential suppresses the other endpoint. The dominant separations obey $\omega\operatorname{Re}\tau\sim\log(\omega^3/g)\gg1$. The cancellation is exact for the displayed leading kernels integrated over the complete QZM cycle, reproducing the molecular result of \cite{BPSU15}. Independently, the two nondegenerate critical points of the holomorphic superpotential have the same fermion parity, giving $|I_W|=2$ and the exact result $E_0=0$ \cite{BPSU15}.

Both channels are positive on the real separation axis. On the complex cycle we continue their ordered $\tau>0$ expressions: $S_F^2$ retains its sign under $\tau=s+i\pi/\omega$, whereas $G_y^{(0)}$ acquires $e^{i\pi}$. This relative hidden topological angle permits the integrated cancellation \cite{BPSU15}. In the magnetic-bion problem below, the repulsive Coulomb weight admits a real separation integral.

The two SQM examples organize one fermion exchange and the fermion--scalar cancellation into one and two derivatives of the same bosonic weight. The gauge-theory calculation follows the same steps, with three-dimensional separation and Laplacians replacing the one-dimensional derivatives.

\section{\texorpdfstring{$\N=1$}{N=1} SYM: magnetic bions and confinement}
\label{sec:n1sym}

We work explicitly with $SU(2)$ and fundamental monopoles. The four-dimensional coupling is $g_4$, the reduced coupling is $g_3^2=g_4^2/L$, and center symmetry gives $v=\pi/L$. The fundamental-monopole action is $S_0=\frac12 S_I^{(4d)}$, where $S_I^{(4d)}=8\pi^2/g_4^2$ is the four-dimensional instanton action; $S_I$ without the superscript denotes the SQM instanton action. In $\N=2,4$ SYM, center symmetry specifies a background point on the moduli space; it is not selected by a generated potential.

For the asymptotically free theories, with strong scale $\Lambda$, the weakly coupled small-circle regime is $L\Lambda\ll1$, where $g_4^2(1/L)\ll1$ and $S_0$ is large; for $\N=4$ SYM, which has no strong scale, weak coupling is imposed directly. We work to leading nonvanishing order in $e^{-S_0}$, where monopoles and bions form a dilute gas. The bion size is set by the Coulomb coefficient $c=O(L/g_4^2)$, parametrically larger than the monopole cores of size $v^{-1}$, so the separation integral is governed by the leading Coulomb kernel. Corrections are controlled by $g_4^2(1/L)$, and the semiclassical analysis breaks down when $L\Lambda=O(1)$; the fate of the gauge-sector mass gap as $L\to\infty$ is a separate question of infrared dynamics on $\mathbb R^4$ \cite{PU09,AP11}. Equal holonomy expectation values do not imply equal quantum measures or fluctuation spectra: in QCD(adj) with $n_f>1$ the holonomy fluctuation has a perturbative mass of order $g_4/L$, so its exchange is screened at the bion scale \cite{AP11}, while in SYM the relevant Cartan scalars are massless at the order considered. We therefore keep matching factors and Coulomb coefficients theory dependent.

In $\N=1$ SYM at small $L$, neutral bions stabilize center symmetry and the holonomy gives the charged gauge bosons mass $v$ \cite{PSU12}. The light fields are the dual photon $\sigma$, the holonomy fluctuation and the Cartan gaugino. The Bogomolny--Prasad--Sommerfield (BPS) monopole $M_1$ and Kaluza--Klein (KK) monopole $M_2$ each have two gaugino zero modes \cite{DHKM}. Writing the local holonomy eigenvalue separation as $v+\delta v(\vec x)$, define the dimensionless fluctuation
\begin{equation}
 b(\vec x)=\frac{4\pi}{g_3^2}\,\delta v(\vec x).
\label{eq:holonomy-fluctuation}
\end{equation}
To leading semiclassical order, the BPS and KK actions are $S_0+b$ and $S_0-b$, respectively. At zero Yang--Mills angle, their monopole and anti-monopole operators are, up to matching factors,
\begin{equation}
 \begin{aligned}
 M_1&\sim e^{-S_0-b+i\sigma}\lambda\lambda,
 &\qquad \Mb_1&\sim e^{-S_0-b-i\sigma}\bar\lambda\bar\lambda,\\
 M_2&\sim e^{-S_0+b-i\sigma}\lambda\lambda,
 &\qquad \Mb_2&\sim e^{-S_0+b+i\sigma}\bar\lambda\bar\lambda.
 \end{aligned}
 \label{eq:n1-monopole-operators}
\end{equation}
An anti-monopole retains the holonomy factor of its monopole partner and reverses the magnetic phase \cite{PSU12}. Single monopoles cannot generate a bosonic potential with their zero modes unsaturated. The magnetic pairs $[M_1\Mb_2]$ and $[M_2\Mb_1]$ can saturate their modes internally. At center symmetry they have magnetic charges $\pm2$ and zero topological charge; their local bosonic operators carry $e^{\pm2i\sigma}$, with the leading holonomy factors cancelling \cite{Unsal07,Unsal08}.

\subsection{The super-separation}
A self-dual constituent breaks the chiral supercharges. Its supersymmetry-generated fermion zero mode is $\lambda_0=\sigma^{\mu\nu}F_{\mu\nu}\theta\propto\sigma^kB_k\theta$ and, outside the core, has the tail of the massless three-dimensional fermion propagator,
\begin{equation}
 S_F(\vec x)=\frac{\vec\sigma\cdot\vec x}{4\pi|\vec x|^3}.
\label{eq:cartan-fermion-propagator}
\end{equation}
The constituent coordinates are a chiral point $(\vr_1,\theta)$ and an anti-chiral point $(\vr_2,\bth)$. In geometric normalization the supertranslation algebra acts as
\begin{equation}
 \delta\theta=\xi,\quad\delta\bth=\bar\xi,
 \qquad\delta\vr_1=\theta\vec\sigma\bar\xi,
 \quad\delta\vr_2=-\xi\vec\sigma\bth.
\end{equation}
Consequently, for $\vr=\vr_2-\vr_1$,
\begin{equation}
 \vr_s=\vr+\theta\vec\sigma\bth,
 \qquad\delta\vr_s=0.
 \label{eq:rs}
\end{equation}
These are the supertranslations induced on separated BPS constituents, up to gauge transformations. In the sector with only relative translations and their fermionic collective coordinates, a supertranslation can set both odd coordinates to zero while leaving $\vr_s$ fixed. The invariant interaction is therefore the bosonic function evaluated at $\vr_s$. Internal gauge orientations have been integrated into the constituent measure; their long-range dependence is absent in the Abelian exchange kernel used here. This is the spatial reduction of the chiral--anti-chiral interval of \cite{Yung88}. Appendices~\ref{sec:norm} and \ref{app:n4-components} recover the same shift from component exchanges.

\subsection{Nonzero bion amplitude}
The constituents of a magnetic bion have equal magnetic charges and opposite scalar charges under the holonomy fluctuation $b$. Their magnetic and scalar forces are both repulsive.\footnote{The holonomy dependence $e^{\pm b}$ is a real scalar-source coupling. Writing $\phi$ for the dimensionless holonomy angle, $b=(4\pi/g_4^2)\delta\phi$. A dyon of definite electric and magnetic charges $(n_e,n_m)$ wrapping the circle instead contributes schematically $e^{-LM}e^{i n_e\phi+i n_m\sigma}$, with $M$ its mass. The holonomy-mediated interaction between monopole-instantons is scalar, not an electric Coulomb interaction: its coefficient scales as $1/g_4^2$, whereas exchange between fixed electric charges scales as $g_4^2$. The two monopole scalar sources each scale as $g_4^{-2}$, whereas the unrescaled $\phi$ propagator scales as $g_4^2$ \cite{AP11,PU11,PSU12}.} At the order considered,
\begin{equation}
 \begin{aligned}
 V(r)&=\underbrace{\frac{4\pi L}{g_4^2r}}_{\text{dual-photon exchange}}
      +\underbrace{\frac{4\pi L}{g_4^2r}}_{\text{holonomy-scalar exchange}}
      =\frac cr,\\
 c&=\frac{8\pi}{g_3^2}=\frac{8\pi L}{g_4^2}>0,
 \qquad r\gg v^{-1}.
 \end{aligned}
 \label{eq:V}
\end{equation}
Here $V(r)\equiv V_{\rm cl}(r)$ denotes the ordinary bosonic interaction. The quantity we compute is the bosonic projection of the two-event amplitude. We use a uniform notation for SYM, with $\N=1$ in this section. With slowly varying background fields held fixed, write
\begin{equation}
 \begin{aligned}
 \left.\langle M_1(x)\Mb_2(y)\rangle_{\rm fluct}\right|_{\rm bos}
 &\simeq \mathcal C_{\N}(r)e^{2i\sigma(R)},\\
 \mathcal C_{\N}(r)
 &=\mathcal K_{\N}e^{-2S_0}e^{-V(r)}\mathcal P_{\N}(r),
 \qquad
 \mathcal A_{\N}=\int\dd^3r\,\mathcal C_{\N}(r),
 \end{aligned}
 \label{eq:two-event-amplitude}
\end{equation}
where $R=(x+y)/2$, $r=|y-x|$, and derivative corrections to the local operator are omitted. The subscript denotes contraction of fluctuations in the constituent background, rather than a full vacuum expectation value with the dual-photon zero mode integrated. The factor $\mathcal P_{\N}$ comes from saturating all constituent fermionic collective coordinates; $\mathcal K_{\N}$ collects separation-independent measures and matching factors. This is the correlator and coarse-graining interpretation of the magnetic-bion calculation \cite{Unsal07,AP11}. The coefficient belongs to the connected cluster expansion of $\log Z$. Here the isolated monopoles have unsaturated fermion zero modes, so their disconnected product has no bosonic projection. These contractions can arise from tree-level propagation between Grassmann-valued constituent sources.

\begin{figure}[t]
\centering
\begin{adjustbox}{max width=.58\textwidth}
\includegraphics[page=2]{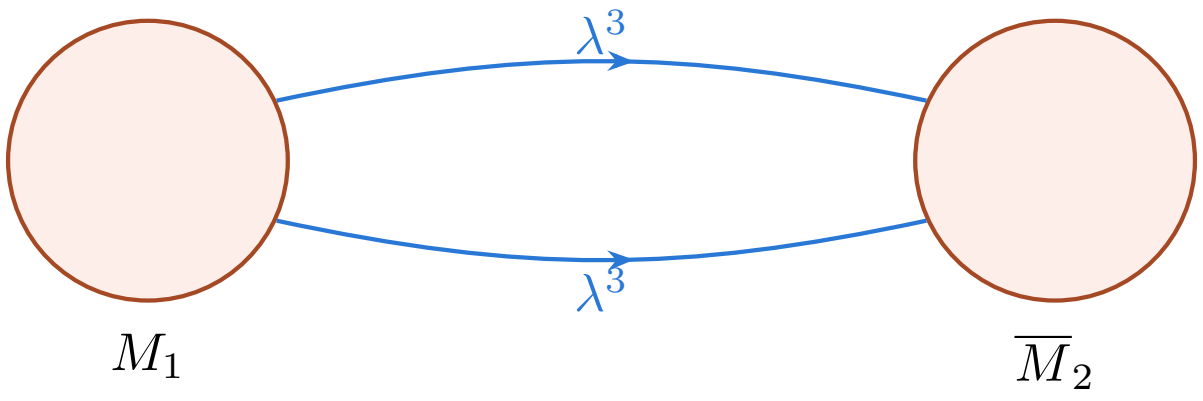}
\end{adjustbox}
\caption{The magnetic bion $M_1\Mb_2$ in $\N=1$ SYM. Two Cartan-fermion exchanges saturate the fermion zero modes of both constituents. Each line contributes $c/r^2$ in the collective-coordinate normalization, giving the kernel $c^2r^{-4}e^{-c/r}$. The orange disks represent the monopole cores.}
\label{fig:n1-bion-cartoon}
\end{figure}

Supersymmetric quasi-moduli give a generating prescription for this amplitude. The completion $S_{\rm eff}=2S_0+V(|\vr_s|)$ retains the same ordinary bosonic part; its additional terms contain fermionic collective coordinates and are nilpotent. Their exponential generates the saturation channels and their combinatorial factors. We choose $\int\dd^2\theta\,\dd^2\bth\;\theta^1\theta^2\bth^1\bth^2=1$, where $1,2$ label spinor components, and use the product measure for several $R$-indices. Then
\begin{equation}
 \begin{aligned}
 \int\dd^3r\,\dd^2\theta\,\dd^2\bth\;e^{-V(|\vr_s|)}
 &=\int\dd^3r\,\nabla^2e^{-V(r)}\\
 &=\int\dd^3r\,\mathcal P_1(r)e^{-V(r)}.
 \end{aligned}
 \label{eq:berezin3}
\end{equation}
For $r>0$, harmonicity of $1/r$ gives
\begin{equation}
 \nabla^2e^{-c/r}
 =\frac{c^2}{r^4}e^{-c/r}
 =(4\pi c)^2S_F(\vr)^2e^{-c/r}.
 \label{eq:r4}
\end{equation}
Here $S_F(\vr)^2\equiv\frac12\operatorname{tr}[S_F(\vr)S_F(\vr)]=(4\pi)^{-2}r^{-4}$ denotes the spinor-contracted product of two fermion propagators, shown in Fig.~\ref{fig:n1-bion-cartoon} \cite{Unsal07,AP11}.\footnote{In non-supersymmetric QCD(adj) with $2\leq n_f\leq5$ adjoint Weyl flavors, the leading channel contains $2n_f$ fermion propagators and no additional scalar Yukawa channel:
\begin{equation}
 S_F(\vr)^{2n_f}e^{-c_{\rm adj}/r}
 \equiv [S_F(\vr)^2]^{n_f}e^{-c_{\rm adj}/r}
 =\frac{e^{-c_{\rm adj}/r}}{(4\pi)^{2n_f}r^{4n_f}}.
\label{eq:adj-fermion-kernel}
\end{equation}
This single channel does not assemble into the supersymmetric total derivative $(\nabla^2)^{n_f}e^{-c_{\rm adj}/r}$. Absorbing the constant propagator normalizations, zero-mode residues and constituent measures into $\mathcal K_{n_f}^{\rm adj}>0$, the magnetic-bion amplitude is
\begin{equation}
 \begin{aligned}
 \mathcal A_{n_f}^{\rm adj}
 &=\mathcal K_{n_f}^{\rm adj}e^{-2S_0}
   \int\dd^3r\,r^{-4n_f}e^{-c_{\rm adj}/r}\\
 &=4\pi\mathcal K_{n_f}^{\rm adj}e^{-2S_0}
   c_{\rm adj}^{\,3-4n_f}\Gamma(4n_f-3)>0.
 \end{aligned}
\label{eq:adj-bion-amplitude}
\end{equation}
It multiplies $e^{2i\sigma}$; the conjugate bion multiplies $e^{-2i\sigma}$. At the bion scale, the holonomy exchange is screened, so $c_{\rm adj}=4\pi/g_3^2=4\pi L/g_4^2$ to leading order \cite{Unsal07,AP11}.}
Supersymmetry fixes the coefficient in \eqref{eq:r4} relative to $V$ in these coordinates; the Jacobian to normalized zero modes remains part of the overall amplitude. The contact term $\nabla^2V$ is absent for separated constituents. The fermion prefactor $r^{-4}$ supplies the large-separation suppression. Writing it in the exponent gives the familiar $4\log(r/r_*)$ effective binding term, with the reference length $r_*$ absorbed into the normalization. Including the radial measure, the weight $r^{-2}e^{-c/r}$ peaks at $r_b=c/2\sim L/g_4^2\gg L$.

The constituent measures and zero-mode Jacobians factor from the separation integral. Integrating the positive kernel in \eqref{eq:r4} gives
\begin{equation}
 \begin{aligned}
 \int\dd^3r\,\nabla^2e^{-c/r}
 &=4\pi c^2\int_0^\infty\frac{\dd r}{r^2}\,e^{-c/r}\\
 &=\Big[4\pi r^2\partial_re^{-c/r}\Big]_0^\infty
 =4\pi c>0.
 \end{aligned}
 \label{eq:flux}
\end{equation}
The boundary expression follows from the divergence theorem applied to $\nabla_{\vr}e^{-c/r}$ in the space of relative separations. The inner endpoint vanishes because $e^{-c/r}$ suppresses every inverse power of $r$, while $r^2\partial_re^{-c/r}\to c$ at infinity. Thus
\begin{equation}
 [M_1\Mb_2]\sim\mathcal A_1e^{2i\sigma},
 \qquad \mathcal A_1=\mathcal K_1e^{-2S_0}(4\pi c)>0,
 \label{eq:n1-bion-amplitude}
\end{equation}
where $\mathcal K_1>0$ includes the constituent measures, determinants, matching factors and zero-mode Jacobians. Together with the conjugate event this produces the dual-photon potential and confinement, the bion counterpart of Polyakov's mechanism \cite{Polyakov77}. The extension of the leading Coulomb kernel to $r=0$ is justified at this order by repulsive suppression: a core cutoff $r_{\rm core}\sim v^{-1}\ll c$ gives only exponentially small endpoint terms. This does not determine the full short-distance measure.

The neutral pairs $[M_1\Mb_1]$ and $[M_2\Mb_2]$ carry the holonomy factors $e^{-2b}$ and $e^{2b}$, respectively. Their interaction $V=-c/r$ is attractive and requires an integration-cycle prescription. Analytically continuing the repulsive integral to that sector gives the familiar relative phase $e^{i\pi}$ and the opposite sign, in agreement with the neutral and magnetic terms in the supersymmetric potential \cite{AU12,PSU12,Behtash15a}. The divergent real-axis integral of $e^{+c/r}$ cannot be evaluated by discarding its inner endpoint. The phase records the prescribed continuation, rather than following from the Coulomb sign without a choice of cycle.

For the Coulomb kernel, a single Laplacian gives the nonzero separation integral in \eqref{eq:flux}, whereas the additional Laplacians of extended SYM make the integral vanish. In one-dimensional SQM the one-derivative primitive is instead the weight itself, which approaches one. This distinction explains why the same quasi-moduli construction gives different boundary terms in the two settings.

\section{\texorpdfstring{$\N=2$}{N=2} SYM: three channels and a vanishing amplitude}
\label{sec:n2sym}

\begin{figure}[!tp]
\centering
\begin{adjustbox}{max width=.85\textwidth,max totalheight=16cm,keepaspectratio}
\includegraphics[page=3]{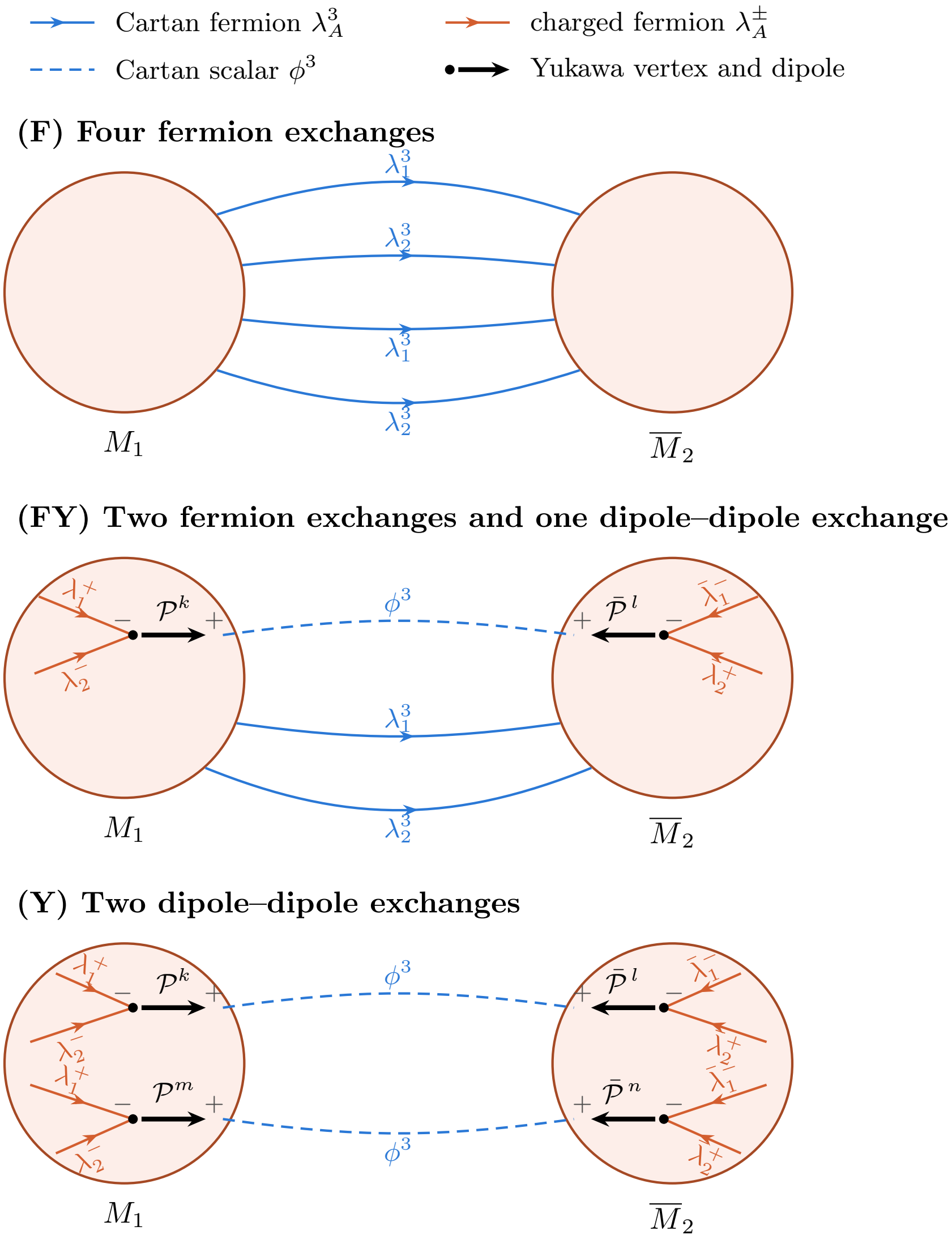}
\end{adjustbox}
\caption{The three exchange channels of the $\N=2$ magnetic bion $M_1\Mb_2$. The charged zero-mode components (orange) remain in the monopole cores and enter the Yukawa vertices (black dots). The Cartan fermions (solid blue lines) and Cartan scalar $\phi^3$ (dashed blue lines) connect the constituents. Black arrows indicate the dipoles $\mathcal P^k$ and $\bar{\mathcal P}^{\,l}$ generated in the cores; each dipole--dipole exchange is proportional to $\mathcal P^k\bar{\mathcal P}^{\,l}\partial_k\partial_l(1/r)$. (F) Four fermion exchanges give $c^4/r^8$. (FY) Two fermion exchanges and one dipole--dipole exchange give $-8c^3/r^7$. (Y) Two dipole--dipole exchanges give $12c^2/r^6$. These weights use the collective-coordinate normalization and multiply the common Coulomb factor $e^{-c/r}$. Each channel saturates all four zero modes at each constituent; their integrals have the ratio $1:-2:1$ and cancel.}
\label{fig:diagrams}
\end{figure}

Adding an adjoint chiral multiplet leaves the classical monopole saddle unchanged at zero expectation value of the additional scalar, but gives each monopole four fermionic zero modes and introduces a scalar Yukawa interaction. The classical magnetic-bion interaction remains $V=c/r$, with $c$ as in \eqref{eq:V}. The new ingredient is how the zero modes can be saturated. Figure~\ref{fig:diagrams} shows the three possibilities.

\subsection{Fermion tails and dipole sources}
\label{sec:diagrams}

In a gauge in which the asymptotic holonomy is diagonal, the adjoint fermions take the matrix form
\begin{equation}
 \lambda_A=\lambda_A^aT^a
 =\frac12\begin{pmatrix}
  \lambda_A^3 & \lambda_A^+\\
  \lambda_A^- & -\lambda_A^3
 \end{pmatrix},
 \qquad \lambda_A^\pm\equiv\lambda_A^1\mp i\lambda_A^2,
 \qquad A=1,2.
 \label{eq:n2-fermion-matrix}
\end{equation}
Here $T^a=\tau^a/2$, with $\tau^a$ the Pauli matrices acting on color indices; spinor indices are suppressed. The diagonal component $\lambda_A^3$ is neutral under the unbroken $U(1)$, while the off-diagonal components $\lambda_A^\pm$ carry opposite charges. In each zero mode, the charged components are localized in the monopole core and the Cartan component has a long-range tail. At distance $\rho\gg v^{-1}$ from a constituent,
\begin{equation}
 \lambda_A^{\pm}=O(e^{-v\rho})\,\theta^A,\qquad
 \lambda_A^3\propto\frac{\vec\sigma\cdot\hat\rho}{\rho^2}\,\theta^A,
 \qquad A=1,2.
 \label{eq:n2-zero-mode-tails}
\end{equation}
These are components of the same zero modes and carry the same fermionic collective coordinates. At large constituent separation, the Cartan tails give massless fermion exchange, with $S_F(\vr)\propto r^{-2}$ as in Section~\ref{sec:n1sym}. The charged components contribute through their interactions inside the cores.

The Yukawa coupling $\bar\phi\,\varepsilon^{AB}[\lambda_A,\lambda_B]$ combines two zero modes into a source for the additional Cartan scalar $\phi$. The Cartan components commute; the source for $\phi^3$ therefore involves oppositely charged components and is localized in the core. At each Yukawa vertex two fermionic collective coordinates are absorbed. The resulting source can communicate with the other constituent by exchanging the massless Cartan field. On $\mathbb R^4$, the analogous fermion-bilinear Higgs field of the $\N=2$ super-instanton mediates the interaction between instantons that lifts all but four of their $8n$ zero modes \cite{DKM96}.

The source has a dipole moment. This follows directly from the scalar response in the monopole background. With $\Phi=A_4$ and the vector bilinear $\mathcal P^k=\theta^1\sigma^k\varepsilon\theta^2$, the component calculation gives
\begin{equation}
 \phi_{\rm cloud}\propto\mathcal P^kD_k\Phi,
 \qquad
 \phi_{\rm cloud}^{\rm Cartan}(\boldsymbol\rho)
 \propto\mathcal P^k\partial_k\frac1\rho,
 \qquad \rho\gg v^{-1}.
 \label{eq:n2-dipole-cloud}
\end{equation}
The field has no $1/\rho$ term. Its leading tail is a dipole, whose moment is a bilinear in the zero-mode coordinates. Appendix~\ref{sec:tHP} derives this response and its matching to the core. Localization identifies where the Yukawa source is formed, while \eqref{eq:n2-dipole-cloud} establishes its multipole character.

These dipoles are related to the spin carried by the fermionic collective coordinates. As reviewed by Harvey \cite[Sec.~4.3]{Harvey96}, the adjoint zero modes form a spin-$\tfrac12$ doublet under the combined spatial and gauge rotations preserved by the monopole; quantizing them supplies the spin states of the monopole supermultiplet. The bilinear $\mathcal P^k$ selects the vector channel of two such coordinates. In the Lorentzian monopole-superpartner construction, the dipole moment is proportional to the zero-mode angular-momentum operator \cite{KN99}. Here $\mathcal P^k$ remains Grassmann valued and is integrated over in the Euclidean amplitude.

One exchange of $\phi$ between the two sources is therefore a dipole--dipole interaction. The unit-normalized free scalar Green function and its two derivatives, for $r>0$, are
\begin{equation}
 G_\phi(\vr)=\frac1{4\pi r},\qquad
 D_{ij}(\vr)\equiv\partial_i\partial_jG_\phi(\vr)
 =\frac{3\rh_i\rh_j-\delta_{ij}}{4\pi r^3}.
 \label{eq:n2-dipole-kernel}
\end{equation}
Thus the field of one dipole falls as $\rho^{-2}$, and the exchange between two dipoles falls as $r^{-3}$. The scalar here is the additional adjoint field; the holonomy and dual-photon exchanges already enter the common Coulomb weight $e^{-c/r}$.

\subsection{Three channels and a vanishing bion amplitude}
\label{sec:n2-channel-sum}

For a bosonic contribution, all four zero modes at each constituent must be saturated. A fermion line uses one mode at each end, while a dipole exchange uses two at each end through the Yukawa vertices. This gives precisely the three channels in Fig.~\ref{fig:diagrams}:
\begin{itemize}[leftmargin=1.4em,itemsep=2pt]
 \item Four fermion exchanges give $(r^{-2})^4=r^{-8}$.
 \item Two fermion exchanges and one dipole exchange give $(r^{-2})^2r^{-3}=r^{-7}$.
 \item Two dipole exchanges give $(r^{-3})^2=r^{-6}$.
\end{itemize}
The mixed and two-dipole channels contain two and four Yukawa vertices, respectively. In the last channel all fermionic modes are absorbed inside the cores; the two lines joining the constituents are scalar propagators. These are the three contributions to the prefactor $\mathcal P_2$ in \eqref{eq:two-event-amplitude}, all multiplying the same classical weight $e^{-c/r}$. The remaining calculation fixes their relative coefficients and signs.

Appendix~\ref{sec:norm} derives the source strengths directly from the component action. In the geometric collective-coordinate normalization of Section~\ref{sec:n1sym}, the resulting exchange prefactors are
\begin{equation}
 \begin{aligned}
 \mathcal P_F
 &=(4\pi c)^4S_F(\vr)^4
 =\frac{c^4}{r^8},\\
 \mathcal P_{FY}
 &=-(4\pi c)^3D_{ij}(\vr)
   \operatorname{tr}\!\big[\sigma_iS_F(\vr)\sigma_jS_F(\vr)\big]
 =-\frac{8c^3}{r^7},\\
 \mathcal P_Y
 &=2(4\pi c)^2D_{ij}(\vr)D_{ij}(\vr)
  =\frac{12c^2}{r^6},\\[2pt]
  \mathcal P_2
  &=\mathcal P_F+\mathcal P_{FY}+\mathcal P_Y\\
  &=\frac{c^4}{r^8}-\frac{8c^3}{r^7}+\frac{12c^2}{r^6}
   =\frac{2c^2}{r^6}L_2^{(2)}(c/r),\\
  L_2^{(2)}(u)&=\frac12\bigl(u^2-8u+12\bigr).
 \end{aligned}
 \label{eq:n2-channel-weights}
\end{equation}
Here $S_F^2$ is the spinor-contracted product defined after \eqref{eq:r4}, $S_F^4\equiv(S_F^2)^2$, and repeated spatial indices are summed. The spinor and dipole contractions fix the relative minus sign of the mixed channel. All three terms contribute at the bion scale $r\sim c$. Their sum is a generalized Laguerre polynomial in $u=c/r$, with the standard normalization \cite{DLMF}. It organizes the zero-mode-saturating prefactor multiplying the classical Coulomb weight.

Integrating over the separation gives
\begin{equation}
 \begin{aligned}
 \mathcal A_2
 &=\mathcal K_2e^{-2S_0}
   \int\dd^3r\,[\mathcal P_F+\mathcal P_{FY}+\mathcal P_Y]e^{-c/r}\\
 &=\mathcal K_2e^{-2S_0}\frac{96\pi}{c}\,(1-2+1)=0.
 \end{aligned}
 \label{eq:n2-channel-cancellation}
\end{equation}
The common factor $\mathcal K_2$ contains the constituent measures, determinants, matching factors and zero-mode Jacobians. The separate channel integrals have ratio $1:-2:1$: their sum vanishes after integration, although the kernel is not pointwise zero. The signed prefactor is an amplitude weight, not a positive probability density. The calculation uses the leading separated-constituent fields.

This identifies the microscopic difference from QCD(adj) at $n_f=2$. That theory retains the four-fermion channel, with its own matching factors and Coulomb coefficient, but has no additional scalar Yukawa channels to cancel it. In $\N=2$ SYM the cancellation removes the leading magnetic-bion contribution to the bosonic potential, consistently with the protected Coulomb branch \cite{SW96}. Monopole corrections to its metric and fermionic couplings are compatible with the absence of a potential \cite{SW96,DKMTV97}. The corresponding neutral-bion contribution vanishes with its attractive separation integral defined by the continuation prescribed in Section~\ref{sec:n1sym}.

\subsection{Supersymmetric quasi-moduli}
\label{sec:n2-quasimoduli}

The same three-channel result follows directly from supersymmetric quasi-moduli integration. Each $R$-index adds an independent bilinear to the invariant separation, so
\begin{equation}
 \begin{gathered}
 \vr_s=\vr+\sum_{A=1}^2\theta^A\vec\sigma\bth_A,
 \\[2pt]
 \int\dd^3r\,\dd^4\theta\,\dd^4\bth\;e^{-V(|\vr_s|)}
 =\int\dd^3r\,(\nabla^2)^2e^{-V(r)}.
 \end{gathered}
 \label{eq:berezin4}
\end{equation}
For $V=c/r$, the Grassmann expansion generates the four-fermion, mixed and two-dipole channels with the coefficients in \eqref{eq:n2-channel-weights}:
\begin{equation}
 [\mathcal P_F+\mathcal P_{FY}+\mathcal P_Y]e^{-c/r}
 =(\nabla^2)^2e^{-c/r}.
 \label{eq:n2-kernel-sum}
\end{equation}
Appendix~\ref{sec:norm} reconstructs the super-separation from the component exchanges and identifies the three terms in its Grassmann expansion. Thus quasi-moduli integration organizes the physical processes into a total derivative and fixes their relative weights in one step.

The separation integral is consequently
\begin{equation}
 \int\dd^3r\,(\nabla^2)^2e^{-c/r}
 =\Big[4\pi r^2\partial_r\big(\nabla^2e^{-c/r}\big)\Big]_0^\infty=0.
 \label{eq:zero}
\end{equation}
The repulsive exponential suppresses the inner endpoint, while $\nabla^2e^{-c/r}$ falls as $r^{-4}$ at infinity. In $\N=1$, a single Laplacian gives the nonzero result of Section~\ref{sec:n1sym}; the additional channels in $\N=2$ complete the double Laplacian and make its integral vanish. The next section extends this organization to the full $\N=4$ multiplet.

\section{\texorpdfstring{$\N=4$}{N=4} SYM: the full multiplet and a vanishing amplitude}
\label{sec:n4}

The mechanism of Section~\ref{sec:n2sym} extends through the full monopole multiplet in $\N=4$ SYM. Each fundamental monopole now carries eight fermionic zero modes. Their charged components remain localized in the core, while neutral fields carry the interaction between separated constituents. The scalar dipoles familiar from $\N=2$ are accompanied by fermionic dipoles and by quadrupoles of the gauge and holonomy fields. These additional exchanges complete the cancellation of the magnetic-bion amplitude. The classical interaction remains $V=c/r$, with $c$ as in \eqref{eq:V}.

\subsection{Core sources and long-range fields}
\label{sec:n4-sources}

The Cartan and charged decomposition in \eqref{eq:n2-fermion-matrix}, and the zero-mode tails in \eqref{eq:n2-zero-mode-tails}, now apply to four adjoint Weyl fermions, $A=1,\ldots,4$. A Cartan fermion can be exchanged directly between the constituents, using one zero mode at each end. The charged components instead enter interactions inside the cores. Figure~\ref{fig:n4picture} shows how these interactions produce the other long-range fields.

Two zero modes meet at a Yukawa vertex and source one of the six additional Cartan scalars. As in $\N=2$, the commutator in the source requires charged components and is localized in the core. The scalar response is a dipole field, bilinear in the fermionic collective coordinates. Its far field falls as $\partial(1/\rho)\sim\rho^{-2}$, where $\rho$ is the distance from that core. On $\mathbb R^4$, the six scalars of the $\N=4$ super-instanton are likewise sourced by gaugino bilinears through the Yukawa couplings; their exchange generates the Grassmann quadrilinear action that lifts the non-exact zero modes, and the anti-gauginos appear at higher order in the iterative solution \cite{DHKMV99}.

In $\N=4$ this scalar cloud can meet a third zero mode through another Yukawa coupling. The remaining fermion leg sources the opposite-chirality field, since the kinetic term pairs $\lambda$ with $\bar\lambda$. Schematically, its equation is
\begin{equation}
 \sigma^\mu D_\mu\bar\lambda^{(3)}
 \;\propto\;[\phi^{(2)},\lambda^{(1)}],
 \label{eq:n4-fermion-source}
\end{equation}
where the superscript counts fermionic collective coordinates. This source is again confined to the core. The component solution gives a derivative of the massless fermion propagator, with tail $\partial^2(1/\rho)\sim\rho^{-3}$: it is a fermionic dipole.

At fourth order the gauge field and the holonomy acquire quadrupole fields, whose potentials also fall as $\partial^2(1/\rho)$. There are two contributions to their source. The fermion current combines $\bar\lambda^{(3)}$ with the fourth zero mode, while the scalar current combines two clouds $\phi^{(2)}$. Both are of the same order and are needed for the correct exchange coefficient. Appendix~\ref{app:n4-components} gives the recursion from the component action and the explicit leading-tail source pairings that fix their relative weights. The construction determines the leading Abelian harmonic tails; it does not assume that the full non-Abelian core solution terminates at fourth order.

The falloff of a field from one core and the interaction between two such sources are different. Writing $G(\vr)=1/(4\pi r)$ and using the fermion propagator $S_F$ of Section~\ref{sec:n1sym}, the four exchanges have the structures
\begin{equation}
 \begin{array}{ccl}
 n=1: & S_F(\vr)\sim r^{-2},
     & \text{fermion between point sources},\\[2pt]
 n=2: & \partial_i\partial_jG(\vr)\sim r^{-3},
     & \text{scalar between dipoles},\\[2pt]
 n=3: & \partial_i\partial_jS_F(\vr)\sim r^{-4},
     & \text{fermion between dipoles},\\[2pt]
 n=4: & \partial_i\partial_j\partial_k\partial_lG(\vr)\sim r^{-5},
     & \text{gauge/holonomy between quadrupoles}.
 \end{array}
 \label{eq:n4-exchange-propagators}
\end{equation}
Here $n$ counts the zero modes absorbed at each end; spinor and source-tensor contractions are suppressed. In the geometric collective-coordinate normalization each line scales as $c/r^{n+1}$. The ordinary magnetic and holonomy exchanges already enter the common Coulomb weight $e^{-c/r}$.

\begin{figure}[!tp]
\centering
\begin{adjustbox}{max width=\textwidth}
\includegraphics[page=4]{figs/figures}
\end{adjustbox}
\par\smallskip
{\small (a) The long-range fields exchanged between the constituents.}
\par\medskip
\begin{adjustbox}{width=.90\textwidth}
\includegraphics[page=5]{figs/figures}
\end{adjustbox}
\par\smallskip
{\small (b) How interactions inside the monopole core generate the sources.}
\caption{The exchange fields and core sources of the $\N=4$ monopole--anti-monopole molecule. (a) A cluster of $n$ fermionic collective coordinates at each end gives the line weight $c/r^{n+1}$ for $n=1,\ldots,4$; the zeroth-order Coulomb interaction is kept in the common factor $e^{-c/r}$. The gauge-field channels include both holonomy and magnetic exchange. Short arrows denote dipoles, and double arrows denote quadrupoles. (b) Open circles are zero-mode coordinates, orange lines are their charged core components, black dots are Yukawa or gauge vertices, and gray lines are propagators in the monopole background. The two bottom panels give the fermion-current and scalar-current contributions to the same quadrupole source.}
\label{fig:n4picture}
\end{figure}

\subsection{Exchange channels and a vanishing bion amplitude}
\label{sec:n4diagrams}

\begin{figure}[p]
\centering
\begin{adjustbox}{max totalsize={\textwidth}{.94\textheight}}
\begin{minipage}{\textwidth}
\centering
\begin{adjustbox}{max width=\textwidth}
\resizebox{!}{.80\textheight}{%
\includegraphics[page=6]{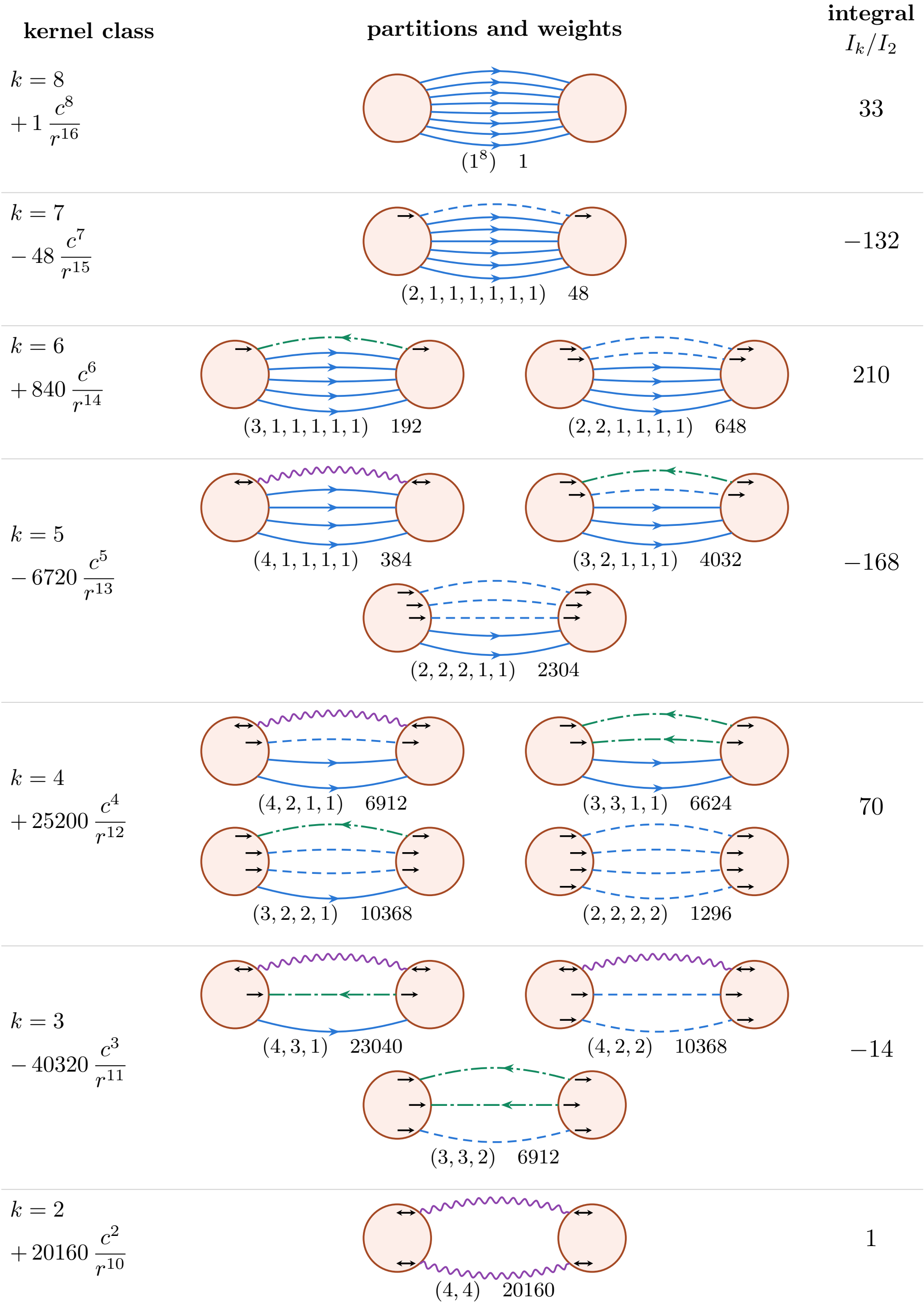}%
}
\end{adjustbox}
\caption{The fifteen exchange diagrams of the $\N=4$ magnetic bion, with line styles as in Fig.~\ref{fig:n4picture}. Each partition saturates eight zero modes at each constituent. Numbers below diagrams give unsigned weights in units of $c^k/r^{8+k}$; the class on the left gives their sign and sum. The right column shows the integrated classes $I_k/I_2$, including $e^{-c/r}$, and sums to zero. Common normalization factors are included in $\mathcal K_4$.}
\label{fig:n4diagrams}
\end{minipage}
\end{adjustbox}
\end{figure}

A bosonic contribution must saturate all eight zero modes at each constituent. If a diagram contains $k$ exchange lines and the $\ell$th line uses $n_\ell$ modes at each end, then
\begin{equation}
 \sum_{\ell=1}^{k}n_\ell=8,\qquad 1\leq n_\ell\leq4,
 \qquad
 \prod_{\ell=1}^{k}\frac{c}{r^{n_\ell+1}}
 =\frac{c^k}{r^{8+k}}.
 \label{eq:n4-channel-counting}
\end{equation}
There are fifteen partitions of eight into parts of size at most four. Figure~\ref{fig:n4diagrams} displays the corresponding diagrams, grouped into seven classes by the number of exchange lines, $k=2,\ldots,8$. Their radial powers follow from \eqref{eq:n4-channel-counting}; the component contractions fix their coefficients and signs.

Using the same geometric normalization as in Section~\ref{sec:n2sym}, the sum of exchange prefactors is
\begin{equation}
 \begin{aligned}
 \mathcal P_4(r)
 ={}&\frac{c^8}{r^{16}}-\frac{48c^7}{r^{15}}
       +\frac{840c^6}{r^{14}}-\frac{6720c^5}{r^{13}}\\
    &+\frac{25200c^4}{r^{12}}-\frac{40320c^3}{r^{11}}
        +\frac{20160c^2}{r^{10}}\\
  ={}&\frac{720c^2}{r^{10}}L_6^{(2)}(u),\qquad u=\frac cr,\\[2pt]
  720L_6^{(2)}(u)
  ={}&u^6-48u^5+840u^4-6720u^3\\
     &+25200u^2-40320u+20160.
 \end{aligned}
 \label{eq:n4lap}
\end{equation}
The first term is the eight-fermion channel. The last comes from the partition $(4,4)$: two exchanges between quadrupoles, each using four zero modes at each core. The intermediate terms contain the mixed fermion, scalar-dipole and higher-multipole exchanges. For example, the three diagrams $(4,3,1)$, $(4,2,2)$ and $(3,3,2)$ make up the $k=3$ class. Their weights and the other individual contractions are retained in Fig.~\ref{fig:n4diagrams}. Thus the full exchange sum again forms a generalized Laguerre polynomial, now of degree six. With $u=c/r$, its separation integral is proportional to the pairing of $L_6^{(2)}(u)$ with $u^4$ in the weight $u^2e^{-u}$, which vanishes by orthogonality. The $\N=2$ cancellation similarly pairs $L_2^{(2)}(u)$ with a constant.

Each separation integral is convergent for the repulsive Coulomb kernel:
\begin{equation}
 \int\dd^3r\,\frac{c^k}{r^{8+k}}e^{-c/r}
 =\frac{4\pi}{c^5}\,\Gamma(k+5).
 \label{eq:n4-class-integral}
\end{equation}
The seven integrated classes, ordered from $k=8$ down to $k=2$, therefore have the ratio $33:-132:210:-168:70:-14:1$. The magnetic-bion amplitude is
\begin{equation}
 \begin{aligned}
 \mathcal A_4
 &=\mathcal K_4e^{-2S_0}
   \int\dd^3r\,\mathcal P_4(r)e^{-c/r}\\
 &=\mathcal K_4e^{-2S_0}\frac{4\pi\,12!}{33c^5}
   \bigl(33-132+210-168+70-14+1\bigr)=0.
 \end{aligned}
 \label{eq:n4-channel-cancellation}
\end{equation}
The common factor $\mathcal K_4$ contains the constituent measures, determinants, matching factors and zero-mode Jacobians. The kernel is not pointwise zero: the cancellation concerns its integral over separation. At $r\sim c$, all fifteen diagrams contribute at the same parametric order. This is the full-multiplet counterpart of the three-channel cancellation in \eqref{eq:n2-channel-cancellation}.

\clearpage
\clearpage

\subsection{Supersymmetric quasi-moduli}
\label{sec:n4-quasimoduli}

The component sum has a compact organization. In geometric coordinates the four $R$-indices contribute independent bilinears to the invariant separation:
\begin{equation}
 \begin{gathered}
 \vr_s=\vr+\sum_{A=1}^{4}\theta^A\vec\sigma\bth_A,
 \\[2pt]
 \int\dd^3r\,\dd^8\theta\,\dd^8\bth\;e^{-V(|\vr_s|)}
 =\int\dd^3r\,(\nabla^2)^4e^{-V(r)}.
 \end{gathered}
 \label{eq:n4-berezin}
\end{equation}
For the leading Coulomb interaction this reproduces all fifteen diagrams and their relative coefficients:
\begin{equation}
 \mathcal P_4(r)e^{-c/r}=(\nabla^2)^4e^{-c/r}.
 \label{eq:n4-kernel-sum}
\end{equation}
Thus supersymmetric quasi-moduli integration generates the fermion, dipole and quadrupole exchanges required to saturate the zero modes, and organizes their sum into a total derivative. The component construction in Appendix~\ref{app:n4-components} recovers the same invariant separation from the physical source pairings.

The integrated result is
\begin{equation}
 \int\dd^3r\,(\nabla^2)^4e^{-c/r}
 =\Big[4\pi r^2\partial_r(\nabla^2)^3e^{-c/r}\Big]_0^\infty=0.
 \label{eq:n4-zero}
\end{equation}
The repulsive exponential suppresses the inner endpoint, and $(\nabla^2)^3e^{-c/r}=O(r^{-8})$ at infinity. This identity is exact for the leading Coulomb kernel. The cancellation removes the leading magnetic-bion contribution to the bosonic potential. It does not exclude monopole contributions to eight-fermion and higher-derivative terms in compactified $\N=4$ SYM \cite{PP97,Dorey01,DP01}. For $k$ monopole-instantons of the same charge in the three-dimensional theory with sixteen supercharges, the lifted fermionic moduli couple through a Grassmann quadrilinear built from the Riemann tensor of the centered moduli space, and their integral gives the Gauss--Bonnet--Chern integrand \cite{DKM97GBC}. For the monopole--anti-monopole pair the separation is a quasi-modulus, and \eqref{eq:n4-zero} is entirely a boundary term at large separation. The neutral sector uses the continuation specified in Section~\ref{sec:n1sym}. In QCD(adj) at $n_f=4$, the same zero-mode count permits at this order only the positive eight-fermion channel, without the additional scalar and superpartner exchanges that complete \eqref{eq:n4-kernel-sum}.

\section{Adjoint mass and a nonzero bion amplitude}
\label{sec:bridge}

A supersymmetric mass $m$ for the additional adjoint chiral multiplet deforms $\N=2$ SYM to $\N=1$. It gives a mass to both the additional scalar and its fermion $\lambda_2$, while $\lambda_1$ remains the light gaugino. The two extra fermion zero modes on each monopole can now be absorbed locally by a mass insertion \cite{PU11}. This gives a direct counterpart of the three-channel calculation in Section~\ref{sec:n2sym}: when the massive multiplet is short-ranged at the bion scale, the two light-gaugino exchanges supply the remaining long-range binding. On $\mathbb R^4$ the deformed theory confines by monopole condensation \cite{tHooft81,SW94}; on $\mathbb R^3\times S^1$ this regime is continuously connected to magnetic-bion confinement \cite{PU11}.

\subsection*{Local mass insertions}
At weak coupling there is a broad hierarchy
\begin{equation}
 r_b^{-1}\ll |m|\ll m_W\sim L^{-1},
 \qquad L\ll |m|^{-1}\ll r_b\sim\frac{L}{g_4^2}.
 \label{eq:mass-hierarchy}
\end{equation}
The mass is small on the core scale, where the parent zero modes describe its local insertions, and large on the binding scale, where the additional fermion and scalar exchanges are exponentially screened. In particular, the scalar propagator has the separation dependence $G_m(r)=e^{-|m|r}/(4\pi r)$, and its derivatives remain short-ranged. This removes the long-range dipole-exchange channels of Fig.~\ref{fig:diagrams}.

\begin{figure}[!htbp]
\centering
\begin{adjustbox}{max width=.93\textwidth}
\includegraphics[page=7]{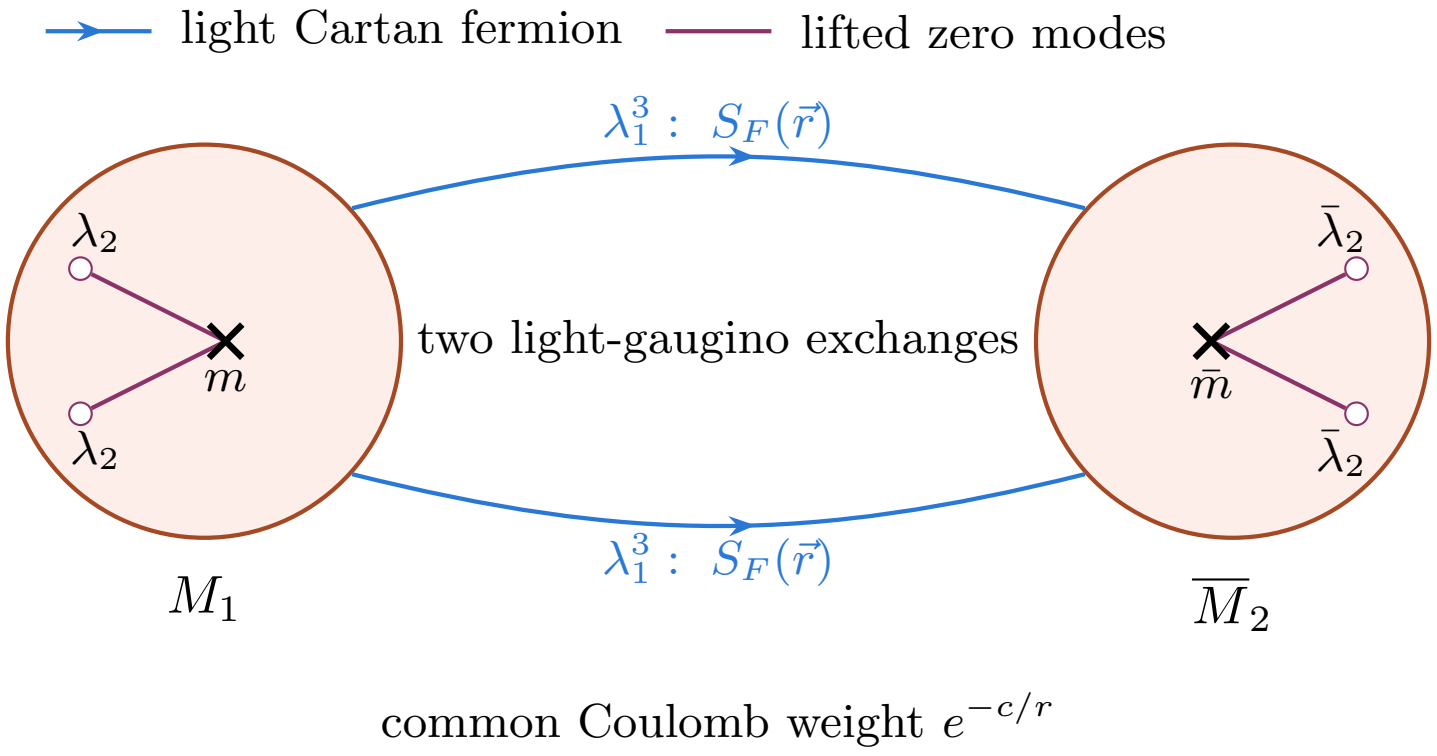}
\end{adjustbox}
\caption{Local mass insertions in the $\N=2\to\N=1$ magnetic bion. The crosses absorb the two $\lambda_2$ zero modes on $M_1$ and the two $\bar\lambda_2$ modes on $\Mb_2$, giving $m\bar m$~\cite{PU11}. Two Cartan-gaugino propagators saturate the remaining modes. In the regime $r_b^{-1}\ll |m|\ll m_W$, the massive chiral multiplet has short range at the bion scale, while mass insertions describe its zero-mode lifting in the cores. The holonomy and dual-photon repulsions enter the common factor $e^{-c/r}$.}
\label{fig:mass-insertion-bion}
\end{figure}

For the magnetic pair $M_1\Mb_2$, the mass absorbs the two $\lambda_2$ modes on $M_1$ and the two $\bar\lambda_2$ modes on $\Mb_2$. Up to constituent matching factors, the resulting operators are
\begin{equation}
 \begin{aligned}
 M_1^{(m)}&\sim m\,e^{-S_0-b+i\sigma}\lambda_1\lambda_1,\\
 \Mb_2^{(m)}&\sim\bar m\,e^{-S_0+b+i\sigma}\bar\lambda_1\bar\lambda_1.
 \end{aligned}
 \label{eq:mass-monopoles}
\end{equation}
Their product carries $|m|^2e^{-2S_0+2i\sigma}$, and the remaining modes are saturated by two Cartan-gaugino propagators, as shown in Fig.~\ref{fig:mass-insertion-bion}. The holonomy and dual-photon repulsions remain in the common factor $e^{-c/r}$, with $c$ as in \eqref{eq:V}. Thus the separation dependence is $S_F(\vr)^2e^{-c/r}$, exactly as in Section~\ref{sec:n1sym}.

\subsection*{The modified quasi-moduli integral}
Let $\theta,\bth$ denote the surviving gaugino coordinates, with the geometric normalization of Section~\ref{sec:n1sym}. Denote the lifted coordinates by $\zeta,\bar\zeta$ and normalize their local mass insertions as $m\zeta_1\zeta_2$ and $\bar m\bar\zeta_1\bar\zeta_2$, with $\int\dd^2\zeta\,\dd^2\bar\zeta\;\zeta_1\zeta_2\bar\zeta_1\bar\zeta_2=1$. The associated constant Jacobians are included in the overall amplitude. Only the surviving coordinates enter the long-range super-separation, $\vr_{s,1}=\vr+\theta\vec\sigma\bth$. The prescription is to insert the local mass factors and then integrate all fermionic collective coordinates:
\begin{equation}
 \begin{aligned}
 \mathcal I_m(\vr)
 &=\int\dd^2\zeta\,\dd^2\bar\zeta\,
          \dd^2\theta\,\dd^2\bth\;
   e^{m\zeta_1\zeta_2+\bar m\bar\zeta_1\bar\zeta_2}
   e^{-c/|\vr_{s,1}|}\\
 &=|m|^2\nabla^2e^{-c/r}
  =|m|^2\frac{c^2}{r^4}e^{-c/r}.
 \end{aligned}
 \label{eq:mass-one}
\end{equation}
The lifted coordinates supply $|m|^2$, while the surviving coordinates generate the two fermion exchanges through the single Laplacian. This is the quasi-moduli expression of the mechanism in Fig.~\ref{fig:mass-insertion-bion}. In the massless theory both species contribute to the long-range kernel and give $(\nabla^2)^2e^{-c/r}$; in the regime \eqref{eq:mass-hierarchy}, local saturation replaces the extra species by its mass factors. The resulting magnetic-bion amplitude is
\begin{equation}
 \begin{aligned}
 [M_1\Mb_2]_m&\sim\mathcal A_m e^{2i\sigma},\\
 \mathcal A_m
 &=\mathcal K_m|m|^2e^{-2S_0}
   \int\dd^3r\,\nabla^2e^{-c/r}
  =4\pi c\,\mathcal K_m|m|^2e^{-2S_0}>0.
 \end{aligned}
 \label{eq:softmass}
\end{equation}
Here $\mathcal K_m>0$ contains the constituent measures, zero-mode Jacobians and threshold matching factors. The integral fixes the leading separation dependence and its nonvanishing result in the long-distance theory below the mass threshold.

\subsection*{The generated potential}
The same mass insertions give the leading monopole superpotential \cite{PU11}. With $X=b-i\sigma$ and at zero Yang--Mills angle,
\begin{equation}
 \mathcal W_m=C(L,g_4)\,m\,e^{-S_0}(e^X+e^{-X}),
 \label{eq:mass-superpotential}
\end{equation}
where $C$ contains the monopole normalization. Eliminating the auxiliary field gives
\begin{equation}
 V_m=2K^{X\bar X}|Cm|^2e^{-2S_0}
       [\cosh(2b)-\cos(2\sigma)],
 \label{eq:mass-potential}
\end{equation}
with $K^{X\bar X}$ the inverse K\"ahler metric at leading order. The magnetic term has the $|m|^2$ dependence found in \eqref{eq:softmass}; the neutral pairs supply the holonomy terms with the integration-cycle prescription described in Section~\ref{sec:n1sym}. The mass deformation therefore turns the vanishing $\N=2$ bion amplitude into the nonzero amplitude that generates the $\N=1$ dual-photon potential.

\section{Conclusions}
\label{sec:conclusions}

Our main conclusions are the following.
\begin{itemize}
\item The leading magnetic-bion contribution to the bosonic potential is nonzero in $\N=1$ SYM and QCD(adj) and vanishes in $\N=2,4$ SYM. Within each theory the classical Coulomb weight is common to all exchange channels; the theories differ in the zero-mode-saturating prefactor, which is fixed by the fields exchanged between the constituents. In $\N=1$ SYM the monopole-generated superpotential gives an equivalent supersymmetric description of the bion-induced potential.
\item In $\N=2$ SYM the fermionic, mixed and scalar channels integrate in the ratio $1:-2:1$. In $\N=4$ SYM the fifteen exchange diagrams, grouped into seven classes, integrate in the ratio $33:-132:210:-168:70:-14:1$. Both sums vanish, while the kernel at fixed separation does not. The neutral-bion contributions, defined by the continuation of Section~\ref{sec:n1sym}, vanish as well.
\item Supersymmetric quasi-moduli integration produces all channels at once, as the total derivative $(\nabla^2)^{\N}e^{-c/r}$, whose integral is a surface term at infinity. For $\N=1$ this surface term is set by the Coulomb tail alone: since $e^{-c/r}\simeq1-c/r$ at large $r$,
\begin{equation}
 \int\dd^3r\,\nabla^2e^{-c/r}=\lim_{R\to\infty}4\pi R^2\,\partial_Re^{-c/R}=4\pi c.
\end{equation}
A further Laplacian annihilates the harmonic tail $1/r$, so for $\N=2,4$ the surface terms involve only faster-falling terms and vanish. Supersymmetric quantum mechanics shows the same mechanism in one dimension: for $\N=1$ the boundary term is the weight $e^{-\Sint}$, and for $\N=2$ it is the force times the weight, which vanishes at both ends.
\item QCD(adj) has no additional scalar Yukawa couplings, so its leading amplitude is the $2n_f$-fermion channel alone. It is positive for $1\leq n_f\leq5$, eq.~\eqref{eq:adj-bion-amplitude}, and generates the dual-photon potential, a mass gap in the gauge sector and confinement. At $n_f=2,4$ the zero-mode counts equal those of $\N=2,4$ SYM, yet the amplitudes differ: the interactions that saturate the zero modes, not their number, decide the coefficient.
\item A supersymmetric mass for the adjoint chiral multiplet of $\N=2$ SYM lifts the extra zero-mode pair on each constituent through local mass insertions. When the massive multiplet is short-ranged at the bion scale, two light-gaugino exchanges provide the long-range binding, and the amplitude becomes $|m|^2$ times the $\N=1$ kernel. The nonzero result comes from the same ingredients that cancel in the parent theory.
\end{itemize}

Table~\ref{tab:summary} collects the six cases.

Based on these results, we conjecture that whenever the constituents of a molecule are complementary BPS objects, which preserve complementary halves of the supersymmetry and carry $k$ Goldstino zero modes each, the molecular amplitude takes the form $\int\dd^Dx\,\mathcal D_k\,e^{-V}$, with $\mathcal D_k$ a $k$-th order supersymmetric differential operator, and that it vanishes whenever $k$ exceeds the minimal order allowed by the long-distance falloff of $V$. In the examples of this paper, $\mathcal D_k\propto\partial_\tau^{\,k}$ in quantum mechanics ($k=1,2$) and $\mathcal D_k\propto(\nabla^2)^{k/2}$ on $\mathbb R^3\times S^1$ ($k=2,4,8$); only the minimal orders, $k=1$ and $k=2$, give a nonzero amplitude.

\subsection*{Prospects}

The analogous deformation of $\N=4$ SYM to $\N=1^*$ lifts six of the eight zero modes on each monopole. The monopole-instantons with their mass insertions are then the ingredients of Dorey's elliptic superpotential \cite{Dorey99,DP01}, and the corresponding bion amplitudes are the next test of the mass-insertion mechanism.

A natural application is the two-dimensional $\N=(2,2)$ $\mathbb{CP}^{N-1}$ model on $\mathbb R\times S^1$ with a supersymmetry-preserving flavor twist, where fractional instantons and their correlated pairs admit a controlled small-circle description \cite{DU12,FKMNS19}. Their relative separation and phase provide a setting in which to extend the construction to internal quasi-moduli and to test the conjecture in two dimensions. The aim would be to organize the known cancellations among bion contributions to the vacuum energy and determine how they change under deformations that reduce supersymmetry. In non-supersymmetric deformations neutral bions acquire ambiguities tied to the Borel resummation of perturbation theory; their relation to infrared renormalons has been studied in \cite{AU12prl,CDU15,FKMNS19}. Extending the calculation to $\mathbb R^2$ would additionally require the size and orientational collective coordinates of ordinary instantons and control of the large-size region \cite{DU12}.

Extended-supersymmetry sigma models provide a related comparison. In a weakly curved regime, the $\N=(4,4)$ model on $T^*\mathbb{CP}^{N-1}$, with Eguchi--Hanson space as the simplest example, contains the $\mathbb{CP}^{N-1}$ instantons on its zero section together with additional fields and interactions \cite{CT09}. A twisted mass for the cotangent directions reduces it to the $\N=(2,2)$ model in a matched decoupling limit \cite{NS09}. Applying supersymmetric quasi-moduli integration to their correlated instanton amplitudes would test the cancellation mechanism and its mass deformation in a two-dimensional setting.

\section*{Acknowledgments}
M.~\"U. thanks Alyosha Yung for conversations in 2015 that formed the basis of the example in Section~\ref{sec:N1QM}, and for recent correspondence; Misha Shifman for inquisitive questions about the fate of bions in $\N=2$ SYM; and Tin Sulejmanpasic and Erich Poppitz for discussions of the higher-dimensional ``curious incidents.'' This work was supported by the U.S.\ Department of Energy, Office of Science, Office of Nuclear Physics, under Award Number DE-FG02-03ER41260, and by the Simons Foundation Grant SFI-MPS-QCD-00014867-02 (Simons Collaboration on Confinement and QCD Strings).  

\subsection*{Use of AI tools}
Claude (Anthropic) and ChatGPT (OpenAI) were used in manuscript development, editing and algebraic cross-checks. The authors are responsible for the scientific claims, calculations, references and final text.

\appendix
\section{SQM collective coordinates and component checks}
\label{app:Sint}

This appendix derives the collective-coordinate transformations used in Sections~\ref{sec:N1QM} and \ref{sec:N2QM}, and checks the relative exchange coefficients directly. We use the common coupling conventions $g$, $a$ and $\omega=2a$. The required constituent profiles are
\begin{equation}
 \phi_I(t)=-a\tanh\frac{\omega(t-t_1)}2,
 \qquad
 \phi_{\Ib}(t)=a\tanh\frac{\omega(t-t_2)}2.
 \label{eq:kinks}
\end{equation}
Their positive velocity profiles and normalization are
\begin{equation}
 \begin{aligned}
 \rho_i(t)&=a^2\operatorname{sech}^2\frac{\omega(t-t_i)}2,
 \qquad \dot\phi_I=-\rho_1,\quad\dot\phi_{\Ib}=\rho_2,\\
 \|\rho\|^2&=\int\dd t\,\rho_i^2=\frac{\omega^3}{6}=\frac g2S_I,
 \qquad S_I=\frac{\omega^3}{3g}.
 \end{aligned}
 \label{eq:rho-N1}
\end{equation}
For $\omega|t-t_i|\gg1$, the leading tails are $\rho_i(t)\simeq\omega^2e^{-\omega|t-t_i|}$. These data fix the zero-mode normalizations and matching coefficients below.

\subsection{Supersymmetric collective coordinates}
\label{app:sqm-superseparation}

Writing the $\N=1$ action \eqref{eq:L} as $S=\int\dd t\,L$, the transformations
\begin{equation}
\delta\phi=\eb\psi-\epsilon\bar\psi,\qquad
\delta\psi=\epsilon(\dot\phi-W'),\qquad
\delta\bar\psi=-\eb(\dot\phi+W'),
\label{eq:susy}
\end{equation}
change the Lagrangian by total derivatives,
\begin{equation}
\delta_\epsilon L=-\frac2g\epsilon\frac{\dd}{\dd t}(\dot\phi\bar\psi),
\qquad
\delta_{\eb}L=-\frac2g\eb\frac{\dd}{\dd t}(W'\psi).
\label{eq:dL}
\end{equation}
These identities require no equations of motion. The algebra closes on time translations on $\phi$, and on the fermions modulo their equations of motion because the auxiliary field has been eliminated.

On $I$, the $\epsilon$ transformation vanishes while $\delta\bar\psi=2\eb\rho_1$; on $\Ib$, the roles are reversed. The broken supercharge generates the fermion zero mode, with the same profile as the translation mode. The dressed constituents are therefore
\begin{equation}
\begin{split}
I &: \quad \phi=\phi_I,\quad \bar\psi=2\bth\rho_1,\quad\psi=0,\\
\Ib &: \quad \phi=\phi_{\Ib},\quad\psi=2\theta\rho_2,\quad\bar\psi=0.
\end{split}
\label{eq:dressed}
\end{equation}
Applying \eqref{eq:susy} and using $\partial_{t_1}\phi_I=\rho_1$ and $\partial_{t_2}\phi_{\Ib}=-\rho_2$ gives
\begin{equation}
\delta\bth=\eb,\qquad\delta t_1=-2\epsilon\bth;
\qquad
\delta\theta=\epsilon,\qquad\delta t_2=-2\eb\theta.
\label{eq:moduli}
\end{equation}
The normalization in \eqref{eq:dressed} makes the fermionic collective coordinates shift with unit coefficient. Each constituent is a point in half-superspace: $(t_1,\bth)$ is anti-chiral and $(t_2,\theta)$ chiral. The preserved supercharge shifts its center by a fermionic bilinear. The commutator translates both centers equally, as required by the supersymmetry algebra.

Equation~\eqref{eq:moduli} implies
\begin{equation}
\delta\tau=-2\eb\theta+2\epsilon\bth,
\qquad\delta(\theta\bth)=\epsilon\bth-\eb\theta.
\label{eq:sqm-separation-variations}
\end{equation}
These variations cancel in $\tau_s=\tau-2\theta\bth$, giving \eqref{eq:taus}. The supersymmetric completion of the leading interaction is therefore \eqref{eq:Seff}.

The common center $T=(t_1+t_2)/2$ is an exact translation collective coordinate. Equation~\eqref{eq:moduli} gives $\delta T=-\epsilon\bth-\eb\theta$, so it transforms into the same odd coordinates that enter $\tau_s$. Their lifting refers to the fermion fluctuation operator at fixed ordinary separation. Along the supersymmetry orbit, the nilpotent displacement of $\tau$ compensates the fermion bilinear. The finite-separation pair is off shell, so an exact symmetry coordinate need not be a zero eigenmode of its unrestricted fluctuation operator. The first-order fermion equations admit a normalizable chiral zero mode only when the asymptotic signs of $W''$ differ. The molecule starts and ends in the same vacuum, so neither constituent mode is an exact zero mode of the combined background.

\subsubsection*{The extended model}
Each constituent preserves two of the four supercharges and carries two fermion zero modes. Choose complementary combinations of supercharges adapted to the instanton and anti-instanton. In the corresponding asymptotic collective-coordinate representation, \eqref{eq:moduli} becomes
\begin{equation}
\delta\bth_A=\eb_A,\qquad\delta t_1=-2\epsilon^A\bth_A;
\qquad
\delta\theta^A=\epsilon^A,\qquad\delta t_2=-2\eb_A\theta^A,
\end{equation}
where $A=1,2$ is summed. Consequently $\tau_s=\tau-2\theta^A\bth_A$ is invariant. This representation uses the supersymmetry algebra on the separated constituents; the component calculation in Appendix~\ref{app:sqm-component} checks the interactions it predicts.
The identity $(\theta^A\bth_A)^2=2\theta^1\bth_1\theta^2\bth_2$ then gives the factor $4$ in \eqref{eq:berezin2}, with the displayed measure convention. This quasi-moduli construction was discussed with A.~Yung (private correspondence); its component realization is the two-channel result of \cite{BPSU15}.

\subsection{The interaction and the fermion overlap}
We check the leading coefficients directly on the sum ansatz, using the common conventions of Sections~\ref{sec:N1QM} and \ref{sec:N2QM}. Write $\phi_1=\phi_I$, $\phi_2=\phi_{\Ib}$, $\phi=\phi_1+\phi_2+a$, $W'(\phi)=\phi^2-a^2$ and $\omega=2a$. The exact algebraic identity
\begin{equation}
W'(\phi)=W'(\phi_1)+W'(\phi_2)+\Delta,
\qquad \Delta=2(\phi_1+a)(\phi_2+a)
\label{eq:sqm-sum-identity}
\end{equation}
and $\dot\phi_1=W'(\phi_1)$, $\dot\phi_2=-W'(\phi_2)$ imply
\begin{equation}
\Sint=\frac2g\int\dd t\left[
 (W'(\phi_1)+W'(\phi_2))\Delta+\frac12\Delta^2\right].
\end{equation}
The kinetic and potential cross terms without $\Delta$ cancel exactly. The $\Delta^2$ contribution is $O((a^4\tau/g)e^{-2\omega\tau})$ and is subleading. The two terms $W'(\phi_i)\Delta$ supply the leading core contributions, each containing the small tail of the other constituent. Near $t_1$,
\begin{equation}
\phi_2+a\simeq2a e^{-\omega\tau}e^{\omega(t-t_1)},
\qquad\dot\phi_1=-\rho_1,
\label{eq:sqm-cross-core-tail}
\end{equation}
and the useful integral is
\begin{equation}
\int\dd t\,\rho_1(t)(\phi_1(t)+a)e^{\omega(t-t_1)}=2a^2.
\label{eq:I1}
\end{equation}
It gives $-(16a^3/g)e^{-\omega\tau}$ from each core. Therefore
\begin{equation}
\Sint\simeq-\frac{4\omega^3}{g}e^{-\omega\tau}
 =-12S_Ie^{-\omega\tau},\qquad S_I=\frac{\omega^3}{3g}.
\label{eq:sqm-sum-interaction}
\end{equation}

For the fermion contribution, substitute \eqref{eq:dressed} into the fermionic action:
\begin{equation}
S_{\rm f}=4\bth\theta\,Y(\tau),\qquad
Y(\tau)=\frac2g\int\dd t\,\rho_1
 [\partial_t+W''(\phi)]\rho_2.
\label{eq:Y}
\end{equation}
Split the integral at a point $t_*$ between the cores. To leading order, $[\partial_t+W''(\phi_{\Ib})]\rho_2=0$ on the right and $[-\partial_t+W''(\phi_I)]\rho_1=0$ on the left. Integration by parts leaves the junction term,
\begin{equation}
Y(\tau)\simeq\frac2g\rho_1(t_*)\rho_2(t_*)
 =\frac{2\omega^4}{g}e^{-\omega\tau}
 =\frac12\Sint'(\tau).
\label{eq:Y-tails}
\end{equation}
The product is independent of $t_*$ at this order. Corrections to the sum-ansatz result are smaller by a relative factor of order $\omega\tau e^{-\omega\tau}$. This checks both the coefficient in \eqref{eq:Seff} and the identification of the fermion zero-mode overlap with the force, at the accuracy of the semiclassical approximation.

For the overlap \eqref{eq:Y}, which includes the action prefactor $2/g$, use
\begin{equation}
W''(\phi)=W''(\phi_2)+2(\phi_1+a),
\qquad [\partial_t+W''(\phi_2)]\rho_2=0.
\label{eq:sqm-isolated-dirac}
\end{equation}
The second equality is exact on the isolated anti-instanton. Thus
\begin{equation}
Y=\frac4g\int\dd t\,\rho_1(\phi_1+a)\rho_2
 \simeq\frac{32a^4}{g}e^{-\omega\tau}
 =6\omega S_Ie^{-\omega\tau}
 \simeq\frac12\Sint'(\tau).
\end{equation}
The same integral \eqref{eq:I1} fixes both coefficients. The interaction receives equal leading contributions from the two cores, whereas the first-order operator in $Y$ annihilates the isolated anti-instanton profile and leaves only the first core's contribution. This proves the relative factor $1/2$ at leading dilute order; it does not assert an exact identity for the full finite-separation sum ansatz.

\subsubsection*{Normalized fermion modes and the propagator}
For the $\N=1$ action, write $\psi_c=\sqrt{2/g}\,\psi$ and $\bar\psi_c=\sqrt{2/g}\,\bar\psi$. The normalized profile is $u_i=\rho_i/\|\rho\|$, with $\|\rho\|^2=gS_I/2$. Equation~\eqref{eq:dressed} therefore gives normalized odd coordinates $\xi=2\sqrt{S_I}\,\theta$ and $\bar\xi=2\sqrt{S_I}\,\bth$, and
\begin{equation}
S_{\rm f}=\bar\xi\xi\,\varepsilon(\tau),\qquad
\varepsilon=\frac{Y}{S_I}
 \simeq\frac{\Sint'}{2S_I}
 =6\omega e^{-\omega\tau}.
\label{eq:sqm-normalized-bilinear}
\end{equation}
In the gap, $u_i(t)\simeq\sqrt{6\omega}\,e^{-\omega|t-t_i|}$. The two tail residues thus multiply the Euclidean propagation factor to give $\varepsilon=6\omega S_F$.

For the chosen ordering, the intermediate vacuum is $\phi=-a$. Its fermion operator and Green function are
\begin{equation}
D_- =\partial_t-\omega,\qquad
D_-^{-1}(t,t')=-\Theta(t'-t)e^{-\omega(t'-t)}.
\label{eq:sqm-ordered-inverse}
\end{equation}
We include the fixed fermion-ordering sign in the endpoint convention and use the positive oriented line kernel
\begin{equation}
S_F(\tau)\equiv-D_-^{-1}(t_1,t_2)
 =e^{-\omega\tau},\qquad \tau=t_2-t_1>0.
\label{eq:sqm-oriented-kernel}
\end{equation}
The propagator of the unrescaled $\N=1$ fields is $(g/2)D_-^{-1}$, whereas $S_F$ denotes its canonical oriented kernel. The Berezin Jacobian is $\dd\bth\,\dd\theta=4S_I\,\dd\bar\xi\,\dd\xi$. With the normalized measure $\dd\bar\xi\,\dd\xi$, the fermionic integral is $\varepsilon e^{-\Sint}$. The fermionic factor in \eqref{eq:berezin1}, before separation integration, is $4S_I$ times this result; that factor belongs to the collective-coordinate normalization, not to the propagator.

\subsection{The two \texorpdfstring{$\N=2$}{N=2} exchange channels}
\label{app:sqm-component}

The complete Euclidean Lagrangian in the conventions of \cite{BPSU15} is
\begin{equation}
g\mathcal L_E=|\dot z|^2+|W'(z)|^2
 +(\bar\chi_1,\chi_2)
 \left[-\partial_t+
 \begin{pmatrix}0&\overline{W''(z)}\\W''(z)&0\end{pmatrix}\right]
 \begin{pmatrix}\chi_1\\\bar\chi_2\end{pmatrix},
\qquad W(z)=\frac13z^3-a^2z.
\label{eq:sqm-extended-action}
\end{equation}
Here $\chi_{1,2}$ and $\bar\chi_{1,2}$ are independent Euclidean Grassmann fields, and the derivative acts on the column to its right. Both conjugate Yukawa couplings are explicit. Its bosonic part is \eqref{eq:sqm-extended-bosonic}.

On the real trajectory, set $x_1=\phi_I$ and $x_2=\phi_{\Ib}$, with the profiles and tail data in \eqref{eq:kinks}--\eqref{eq:rho-N1}. The normalized two-component zero modes obey
\begin{equation}
2N^2\int\dd t\,\rho_i^2=1,\qquad N^2=\frac{3}{8a^3}.
\label{eq:sqm-component-normalization}
\end{equation}
We denote the exchange prefactors by $\mathcal P_F$ and $\mathcal P_Y$; both multiply $e^{-2S_I-\Sint}$ and the common constituent measure.

\subsubsection*{Fermion propagation}
On the sum ansatz $x=x_1+x_2+a$, the matrix element mixing the constituent zero modes is
\begin{equation}
\varepsilon=2N^2\int\dd t\,\dot x_2(\partial_t-2x)\dot x_1.
\label{eq:sqm-overlap-matrix}
\end{equation}
Using $(\partial_t-2x_1)\dot x_1=0$ and $(\partial_t+2x_2)\dot x_2=0$, integration by parts on the two sides of a matching point $t_*$ in the gap reduces the overlap to
\begin{equation}
\varepsilon\simeq2N^2\rho_1(t_*)\rho_2(t_*)
 =12a e^{-\omega\tau}=6\omega S_F(\tau).
\label{eq:sqm-normalized-link}
\end{equation}
Thus two fermion lines give
\begin{equation}
\mathcal P_F=\varepsilon^2
 =(6\omega)^2S_F(\tau)^2
 =36\omega^2e^{-2\omega\tau},
\label{eq:sqm-fermion-prefactor}
\end{equation}
in agreement with \cite{BPSU15}. The propagator $S_F$ is the canonical oriented component defined in \eqref{eq:sqm-oriented-kernel}. The unrescaled matrix propagator following from \eqref{eq:sqm-extended-action} is $gD^{-1}$; its field normalization is already accounted for by the zero-mode measure and matching.

\subsubsection*{Scalar propagation in the constituent background}
Expanding the potential gives
\begin{equation}
\frac12|W'(x+iy)|^2
 =\frac12(x^2-a^2)^2+(x^2+a^2)y^2+O(y^4).
\label{eq:sqm-y-expansion}
\end{equation}
Consequently, the quadratic $y$ action and its propagator in the pair background are
\begin{equation}
\begin{aligned}
S_y^{(2)}&=\frac1g\int\dd t\,yH_y^{\rm pair}y,
&H_y^{\rm pair}&=-\partial_t^2+2\big[x(t)^2+a^2\big],\\
G_y^{\rm bg}(t,t')&=\langle y(t)y(t')\rangle_{I\Ib}
 =\frac g2(H_y^{\rm pair})^{-1}(t,t').
\end{aligned}
\label{eq:sqm-y-background}
\end{equation}
In either vacuum this reduces to
\begin{equation}
G_y^{(0)}(t-t')
 =\frac g2(-\partial_t^2+\omega^2)^{-1}(t,t')
 =\frac{g}{4\omega}e^{-\omega|t-t'|}.
\label{eq:sqm-y-vacuum}
\end{equation}
Both the fermion and scalar therefore propagate across the gap with mass $\omega$.

Projecting the Yukawa vertex onto the normalized zero modes gives the source $J_i(t)=(3/2a^3)\rho_i(t)^2$, with its constituent Grassmann bilinear stripped off. The scalar channel is explicitly
\begin{equation}
\mathcal P_Y=\int\dd t\,\dd t'\,
 J_1(t)G_y^{\rm bg}(t,t')J_2(t').
\label{eq:sqm-y-exchange}
\end{equation}
The core-dependent propagator in this expression is essential. For well-separated constituents it can be matched using the isolated-core operators
\begin{equation}
H_{y,i}=-\partial_t^2+4a^2
 -2a^2\operatorname{sech}^2a(t-t_i).
\label{eq:sqm-isolated-y-operator}
\end{equation}
The identity
\begin{equation}
H_{y,i}\rho_i=4\rho_i^2
\label{eq:Hyrho}
\end{equation}
is exact on an isolated instanton. It gives the scalar cloud sourced by a constituent without constructing the full Green function:
\begin{equation}
y_{{\rm cloud},i}(t)
 =\frac g2H_{y,i}^{-1}J_i(t)
 =\frac{3g}{16a^3}\rho_i(t)
 \simeq6G_y^{(0)}(t-t_i)
\label{eq:sqm-y-matching}
\end{equation}
in the far field. The effective point-source strength is therefore $6$ at each end. Propagation between the matched sources yields
\begin{equation}
\mathcal P_Y\simeq6^2G_y^{(0)}(\tau)
 =\frac{9g}{\omega}e^{-\omega\tau}.
\label{eq:sqm-y-prefactor}
\end{equation}
The factor $6$ includes propagation through the core; replacing $G_y^{\rm bg}$ by $G_y^{(0)}$ in \eqref{eq:sqm-y-exchange} before this matching would not reproduce it \cite{BPSU15}.

Equivalently, applying Green's identity to the fields matched across the gap gives the boundary pairing below, where $W[f,g]=f\dot g-\dot f\,g$. The factor $1/16$ follows from using $H_{y,i}\rho_i=4\rho_i^2$ at each end:
\begin{equation}
\int\dd t\,\dd t'\,\rho_1^2(t)(H_y^{\rm pair})^{-1}(t,t')\rho_2^2(t')
 \simeq\frac1{16}W[\rho_1,\rho_2](t_*)
 =4a^5e^{-\omega\tau}.
\end{equation}
Here the two-core Green function is understood through isolated-core matching at leading dilute order. In the gap the growing tail from the second core pairs with the decaying tail from the first; a component decaying in the same direction drops out of the Wronskian. Multiplication by $(3/2a^3)^2(g/2)$ again gives \eqref{eq:sqm-y-prefactor}.

Since $\varepsilon=\Sint'/(2S_I)$ and $\mathcal P_Y=-\Sint''/(4S_I^2)$, the two channels satisfy
\begin{equation}
\begin{split}
(\mathcal P_F+\mathcal P_Y)e^{-\Sint}
 &=36\left[\omega^2S_F(\tau)^2+G_y^{(0)}(\tau)\right]e^{-\Sint}\\
 &=\frac1{4S_I^2}
   \big[(\Sint')^2-\Sint''\big]e^{-\Sint}
 =\frac{9g^2}{4\omega^6}\partial_\tau^2e^{-\Sint}.
\end{split}
\end{equation}
This leading-order equality fixes the relative normalization and recovers the component result of \cite{BPSU15}. The ordered $\tau>0$ exponentials are the functions analytically continued in the QZM integral; step functions and absolute values specify the propagators only on the real Euclidean-time axis.

\section{Monopole sources and exchange normalization}
\label{app:monopole-sources}

This appendix derives the dipole field and exchange coefficients from the monopole background and component action. The profile calculation identifies the localized source and its long-range field; the action then fixes the relative normalizations independently of the super-separation construction.

The calculation below parallels the $\N=2$ SQM calculation of Appendix~\ref{app:sqm-component} step by step, as Table~\ref{tab:sqm-sym} summarizes. In both cases the background operator need not be inverted: the source produced by the zero modes is that operator acting on the constituent's own profile.

\begin{table}[!ht]
\centering\small
\renewcommand{\arraystretch}{1.3}
\begin{tabular}{@{}p{0.36\textwidth}p{0.56\textwidth}@{}}
\toprule
$\N=2$ SQM & $\N=2$ SYM on $\mathbb R^3\times S^1$\\
\midrule
zero modes $\propto\rho$ & zero modes $\lambda^A=\sigma^kD_k\Phi\,\theta^A$, eq.~\eqref{eq:zm}\\
Yukawa source $\propto\rho^2$ & Yukawa source $\propto\mathcal P^k\varepsilon_{kij}[D_i\Phi,D_j\Phi]$, eq.~\eqref{eq:source}\\
$H_y\,\rho=4\rho^2$ & $\mathcal L\,D_k\Phi=-2s\,\varepsilon_{kij}[D_i\Phi,D_j\Phi]$, eq.~\eqref{eq:tHPid}\\
cloud $\propto\rho$ & cloud $\propto\mathcal P^kD_k\Phi$, a pure dipole, eq.~\eqref{eq:cloud}\\
first- and second-order Wronskians at $t_*$ & free massless fermion propagator and the dipole--dipole flux, eq.~\eqref{eq:surface}\\
$(\Sint')^2$ and $-\Sint''$ & $|\nabla V|^4$, $-4V_iV_jV_{ij}$ and $2V_{ij}V_{ij}$\\
\bottomrule
\end{tabular}
\caption{The $\N=2$ calculation in quantum mechanics and on $\mathbb R^3\times S^1$, step by step: zero modes, Yukawa source, background identity, sourced cloud, pairing between the constituents, and the channel structures. Here $V_i=\partial_iV$ and $V_{ij}=\partial_i\partial_jV$; the channel structures sum to $\partial_\tau^2e^{-\Sint}$ and $(\nabla^2)^2e^{-V}$. One-dimensional derivatives become three-dimensional Laplacians; otherwise the two calculations are the same.}
\label{tab:sqm-sym}
\end{table}

\subsection{The dipole source on the monopole background}
\label{sec:tHP}

The field $\phi$ sourced by the constituent zero modes can be obtained directly from the Prasad--Sommerfield profile \cite{PS75}, without constructing its Green function. We use $(D_iX)^a=\partial_iX^a+\varepsilon_{abc}A_i^bX^c$ and $\Phi=A_4$. With these conventions the displayed profile has orientation
\begin{equation}
 B_k=-D_k\Phi.
 \label{eq:bps}
\end{equation}
The opposite orientation reverses the signs stated below but not the resulting exchange weights. The fields are
\begin{equation}
 \Phi^a=\hat r^a\frac{H(r)}r,\qquad
 A_i^a=\varepsilon_{aij}\hat r_j\frac{1-K(r)}r,
 \qquad K=\frac{vr}{\sinh(vr)},\quad H=vr\coth(vr)-1.
\end{equation}
Their covariant gradient separates into charged and Cartan profiles:
\begin{equation}
 b_k^a\equiv(D_k\Phi)^a
 =f(r)(\delta_{ak}-\hat r_a\hat r_k)+h(r)\hat r_a\hat r_k,
 \quad f=\frac{KH}{r^2},\quad h=\left(\frac Hr\right)'.
 \label{eq:bdecomp}
\end{equation}
The gauge connection cancels the unsuppressed transverse derivative of $\Phi$, leaving $f$, which is exponentially small outside the core. The Cartan component satisfies $h\to r^{-2}$. Up to normalization and the orientation convention, the zero modes are
\begin{equation}
 \lambda^A=\sigma^kb_k\theta^A,\qquad A=1,2.
 \label{eq:zm}
\end{equation}

The Yukawa vertex $\bar\phi\,\varepsilon^{AB}[\lambda_A,\lambda_B]$ converts two modes into a scalar source. The antisymmetric color commutator selects a vector bilinear of modes with different $R$-indices. With $\varepsilon=i\sigma^2$ acting on spinor indices,
\begin{equation}
 \begin{aligned}
 \mathcal P^k&=\theta^1\sigma^k\varepsilon\theta^2,
 \qquad \bar{\mathcal P}^{\,l}=\bth_1\varepsilon\sigma^l\bth_2,\\
 J&=\nu\,\mathcal P^k\varepsilon_{kij}[b_i,b_j],
 \qquad [X,Y]^a=\varepsilon_{abc}X^bY^c.
 \end{aligned}
 \label{eq:source}
\end{equation}
The symmetry of $\sigma^k\varepsilon$ identifies the spin-one channel; two coordinates with the same $R$-index would instead give a scalar. The constant $\nu$ is fixed from the action in Appendix~\ref{sec:norm}. Projection along the unbroken direction gives
\begin{equation}
 \hat r^a\varepsilon_{abc}b_i^bb_j^c
 =f^2\varepsilon_{aij}\hat r^a.
 \label{eq:proj}
\end{equation}
The transverse components contain $fh$. Thus every part of $J$ contains at least one charged profile and is localized in the core, although the scalar field it creates is long ranged.

The background scalar operator is $\mathcal L=-D_iD_i-\operatorname{ad}_\Phi^2$. For a monopole of orientation $B_i=sD_i\Phi$, $s=\pm1$, it obeys
\begin{equation}
 \mathcal L D_k\Phi=-2s\,\varepsilon_{kij}[D_i\Phi,D_j\Phi].
 \label{eq:tHPid}
\end{equation}
To prove this, commute covariant derivatives:
\begin{equation}
 D_iD_iD_k\Phi=D_k(D_iD_i\Phi)
 +2[F_{ik},D_i\Phi]+[D_iF_{ik},\Phi].
 \label{eq:commute}
\end{equation}
The first term vanishes by the Bianchi identity, and $D_iF_{ik}=[\Phi,D_k\Phi]$ turns the last term into $-\operatorname{ad}_\Phi^2D_k\Phi$. Substituting $F_{ik}=s\varepsilon_{ikj}D_j\Phi$ gives \eqref{eq:tHPid}. The profile above has $s=-1$.

The operator is nonnegative: its quadratic form is $\|D_i\chi\|^2+\|[\Phi,\chi]\|^2$. A regular decaying homogeneous solution has vanishing boundary term and hence vanishes. The sourced field is therefore
\begin{equation}
 \phi_{\rm cloud}=-s\frac\nu2\mathcal P^kD_k\Phi
 =\frac\nu2\mathcal P^kD_k\Phi\quad(s=-1).
 \label{eq:cloud}
\end{equation}
This is the scalar field generated by a double broken-supersymmetry variation, the monopole analogue of the fermion-bilinear part of the Higgs field of the $\N=2$ super-instanton \cite{DKM96}. In the three-dimensional theory with eight supercharges, such Grassmann-bilinear contributions to the scalar field were noted as the semiclassical route to the one-instanton term in the scalar propagator \cite{DKMTV97}; related monopole-superpartner dipoles were constructed in \cite{KN99}. Its far field is
\begin{equation}
 \phi_{\rm cloud}^a\longrightarrow
 -\frac\nu2\hat r^a\mathcal P^k\partial_k\frac1r,
 \label{eq:tail}
\end{equation}
a pure dipole. There is no Cartan monopole moment. The isolated-background identity \eqref{eq:cloud} is exact; using its tail to couple two separated constituents is the large-separation approximation.

For completeness, let $\varphi$ be the regular homogeneous solution in the second core's background, matched outside that core to the slowly varying field of the first constituent. Let $\psi$ denote the second constituent's cloud and $J_2=\mathcal L\psi$ its source. Then $\mathcal L\varphi=0$. On a ball enclosing the second core but much smaller than the separation, Green's identity gives
\begin{equation}
 \int J_2\cdot\varphi
 =-\oint\dd S\,(\varphi\partial_n\psi-\psi\partial_n\varphi).
 \label{eq:green}
\end{equation}
Only the linear part $\varphi_{\rm lin}=\vec G\cdot\vec\rho$ couples to the dipole $\psi_{\rm dip}=-\vec d\cdot\hat n/\rho^2$. Their surface pairing is
\begin{equation}
 \oint\dd S\,(\varphi_{\rm lin}\partial_n\psi_{\rm dip}
 -\psi_{\rm dip}\partial_n\varphi_{\rm lin})
 =3\int\dd\Omega\,(\vec G\cdot\hat n)(\vec d\cdot\hat n)
 =4\pi\vec G\cdot\vec d.
 \label{eq:surface}
\end{equation}
The resulting line is proportional to
\begin{equation}
 \mathcal P^k\bar{\mathcal P}^{\,l}\partial_k\partial_l\frac1r.
 \label{eq:line}
\end{equation}
The connection to the mixed vertex in the super-separation follows from the Fierz identity, valid for symmetric traceless $T_{ij}$,
\begin{equation}
 -(\theta^1\sigma^i\bth_1)(\theta^2\sigma^j\bth_2)T_{ij}
 =\mathcal P^k\bar{\mathcal P}^{\,l}T_{kl}.
 \label{eq:dipole}
\end{equation}
Taking $T_{ij}=\partial_i\partial_j(1/r)$ identifies this vertex with \eqref{eq:line}. The two derivatives make the dipole--dipole exchange fall as $r^{-3}$. The parallel with SQM is $H_y\rho=4\rho^2$: in each case the Yukawa source is the background operator acting on a known constituent profile. Appendix~\ref{sec:norm} fixes the relative signs and coefficients.

\subsection{Explicit normalizations and the cancellation from the action}
\label{sec:norm}

The profile calculation determines the functional form of the exchanged fields. We now fix their source strengths and the relative weights $1:-4:2$ directly from the component action, without taking the super-separation as input. The result is the kernel in \eqref{eq:explicit}.

At distances much larger than $L$, $\N=2$ super Yang--Mills theory on $\mathbb R^3\times S^1$ has the same local zero-mode action as six-dimensional $\N=(1,0)$ SYM reduced to three dimensions \cite{BSS77,PU11}. We use this form because all couplings, the Yukawa couplings included, then come from a single covariant derivative, so no relative normalization has to be imported. The fields are $A_M$ ($M=1,\dots,6$, with $\partial_{4,5,6}=0$), where $A_4=\Phi$ is the holonomy and $(A_5,A_6)$ is the complex scalar $\phi$, and two chiral six-dimensional spinors $\psi^A$ ($A=1,2$, an $SU(2)_R$ doublet; their $8$ components are $\lambda^A_\alpha\oplus\bar\lambda_A^{\dot\alpha}$). The Euclidean action is
\begin{equation}
S=\frac1{g_3^2}\int\dd^3x\,\Big[\frac14F^a_{MN}F^a_{MN}+\frac12\,\varepsilon_{AB}\,\psi^{Aa\,T}C\,\Gamma^M(D_M\psi^B)^a\Big],
\label{eq:S6}
\end{equation}
with $g_3^2=g_4^2/L$, $(D_MX)^a=\partial_MX^a+\varepsilon_{abc}A^b_MX^c$, $8\times8$ Euclidean Dirac matrices $\Gamma^M$, chirality $\Gamma_7\psi^A=\psi^A$, and $C\Gamma^MC^{-1}=\Gamma^{M\,T}$ (we take $C=\Gamma^1\Gamma^3\Gamma^5$). The Yukawa couplings are the $M=4,5,6$ terms of $D_M$. The Clifford basis used for the explicit contractions is
\begin{equation}
 \begin{aligned}
 \Gamma^{2j-1}&=\sigma_3^{\otimes(j-1)}\otimes\sigma_1\otimes
                 \mathbf1^{\otimes(d-j)},\\
 \Gamma^{2j}&=\sigma_3^{\otimes(j-1)}\otimes\sigma_2\otimes
                 \mathbf1^{\otimes(d-j)},\qquad j=1,\ldots,d,
 \end{aligned}
 \label{eq:clifford-basis}
\end{equation}
with $d=3$ here and $d=5$ in Appendix~\ref{app:n4-components}. We choose
$\Gamma_7=-i\Gamma^1\cdots\Gamma^6$ and
$\Gamma_{11}=i\Gamma^1\cdots\Gamma^{10}$, respectively.

The supersymmetry transformations are
\begin{equation}
\delta A_M=-\,\varepsilon_{AB}\,\epsilon^{A\,T}C\,\Gamma_M\,\psi^B,\qquad \delta\psi^A=\frac12F_{MN}\Gamma^{MN}\epsilon^A .
\label{eq:susy6}
\end{equation}
The coefficient $-1$ is fixed by invariance. On chiral spinors $(C\Gamma^M)^T=-C\Gamma^M$, so the fermion term varies into $\varepsilon_{AB}\,\delta\psi^{A\,T}C\Gamma^PD_P\psi^B$. With $\Gamma^{NQ}\Gamma^P=\Gamma^{NQP}+\delta^{QP}\Gamma^N-\delta^{NP}\Gamma^Q$ and the covariant Bianchi identity, this becomes $-\varepsilon_{AB}\int F_{NQ}\,\epsilon^{A\,T}C\Gamma^ND_Q\psi^B$, which cancels the variation of the bosonic term. The cubic-fermion terms cancel by the six-dimensional Fierz identity.

For a BPS monopole, $F_{ij}=s\,\varepsilon_{ijk}F_{k4}$, $F_{k4}=D_k\Phi$, with $s=+1$ for $M$ and $s=-1$ for $\Mb$. Then $\frac12F_{MN}\Gamma^{MN}=F_{k4}\,\mathsf N_k$ with
\begin{equation}
\mathsf N_k=\Gamma^{k4}+\frac s2\,\varepsilon_{ijk}\Gamma^{ij}.
\end{equation}
We write $\mathsf N^{(\pm)}_k$ for $s=\pm1$. The matrices $\mathsf N_k$ annihilate half of the chiral spinors (the preserved supercharges) and act on the other half with $\mathsf N_k^\dagger\mathsf N_l=4\delta_{kl}+(\text{antisymmetric})$. The broken directions form a two-dimensional subspace for each $A$, so they give a two-component Grassmann parameter $\theta^A$ for $M$ and $\bar\theta^A$ for $\Mb$: four parameters per constituent, eight in total. The monopole with its zero modes turned on is the finite broken supersymmetry transformation $e^{\delta_\theta}$ of the bosonic monopole. Iterating \eqref{eq:susy6} gives
\begin{equation}
\psi^A=F_{k4}\,\mathsf N_k\,\theta^A,\qquad
A_M^{(2)}=\frac12\delta_\theta^2A_M=F_{k4}\,T_{Mk},\qquad T_{Mk}=-\frac12\,\varepsilon_{AB}\,\theta^{AT}C\,\Gamma_M\mathsf N_k\,\theta^B ,
\label{eq:multiplet}
\end{equation}
and an explicit evaluation shows:
\begin{itemize}[leftmargin=1.4em,itemsep=1pt]
\item $T_{Mk}=0$ for $M=1,\dots,4$. The zero modes do not correct the gauge field or the holonomy.
\item $T_{5k},T_{6k}\neq0$. This is the $\phi$-cloud $\propto \mathcal{P}^kD_k\Phi$ of Appendix~\ref{sec:tHP}, now with its normalization; $T_{5k}+iT_{6k}$ is proportional to the spin-one bilinear $\mathcal{P}^k$.
\item $\psi^{(3)}=A^{(4)}=0$. The series terminates, so the multiplet carried by a monopole is exactly $\{F,\ \psi^A,\ \phi\text{-cloud}\}$.
\end{itemize}

The transformation $e^{\delta_\theta}$ maps solutions to solutions, but we also verified this directly on the Prasad--Sommerfield profile, which has $s=-1$ in these conventions. First, $\psi^A$ solves the zero-mode equation $\Gamma^iD_i\psi+\Gamma^4[\Phi,\psi]=0$. Second, the cloud of \eqref{eq:multiplet} solves the $A_{5,6}$ field equation of \eqref{eq:S6}, sourced by the Yukawa coupling of the zero modes:
\begin{equation}
\big(D_iD_i+{\rm ad}_\Phi^2\big)A_M^{(2)\,b}=\frac12\,\varepsilon_{AB}\,\varepsilon_{abc}\,\psi^{Aa\,T}C\,\Gamma^M\psi^{Bc},\qquad M=5,6 .
\label{eq:yuk6}
\end{equation}
 For $M=1,\dots,4$ the right-hand side vanishes identically. Equation~\eqref{eq:yuk6} is the identity \eqref{eq:tHPid} with $\nu$ fixed by the action. The zero-mode norm, $\frac1{g_3^2}\int\dd^3x\,\psi^{a\dagger}\psi^a=4S_0\,\bar{\theta} \theta$, with $S_0=4\pi v/g_3^2$, gives the Jacobian to orthonormal Grassmann coordinates. It is a constant power of $4S_0$ that multiplies all three classes equally, so it plays no role in what follows.

At large separation, each constituent acts as a localized source for the free long-range fields, read off from its tail (field $=$ propagator $\times$ source). The Gaussian integral over the free fields gives $e^{W}$ with $W=\sum J_1GJ_2$. For a field with quadratic action $\frac1{2g_3^2}\int\chi K\chi$ this is the pairing
\begin{equation}
W_\chi=\frac1{g_3^2}\int\dd^3x\;\chi_1\,K\chi_2 ,
\end{equation}
where $K\chi_2$ is a distribution supported at $\Mb_2$ and $\chi_1$ is smooth there. This rule applies to $A_4,A_5,A_6$ and to $\psi^A$. The magnetic field is fixed by the Gauss constraint rather than by a source term in the action. In the dual description the monopole couples to the dual photon as $e^{i\sigma}$, so its pairing has the opposite sign, $W_B=-\frac1{g_3^2}\int\vec B_1\cdot\vec B_2$. This sign is not a choice; it is what makes two monopoles of the same orientation exert no force on each other, $W_\Phi+W_B=\frac{4\pi}{g_3^2r}(1-1)=0$.

Put $M$ at the origin and $\Mb$ at $\vr$, both with holonomy deficit $-1/r$.
\begin{itemize}[leftmargin=1.4em,itemsep=2pt]
\item \emph{Coulomb.} $W_{\rm bos}=\frac1{g_3^2}\big(\frac{4\pi}r+\frac{4\pi}r\big)=\frac{8\pi}{g_3^2r}$, from the holonomy and the magnetic field (attractive for $M\Mb$).
\item \emph{Fermion line.} The tail of the second constituent solves the free Dirac equation away from $\vr$, so only the trace of $\partial_l\partial_k(1/\rho)$ survives in $C\Gamma^l\partial_l\psi_2$. This gives the localized source $4\pi\,\delta^3(x-\vr)\,C(\Gamma^4-\Gamma^{123})\bth$, and
\begin{equation}
W_\psi=\frac{4\pi}{g_3^2}\,\varepsilon_{AB}\,\psi_1^A(\vr)^T\,C\,(\Gamma^4-\Gamma^{123})\,\bth^B,
\qquad \psi_1^A(\vr)=\partial_k\Big(-\frac1r\Big)\mathsf N^{(+)}_k\theta^A .
\end{equation}
This is one propagator between the two zero modes. The same value is obtained with the source placed at $M$ instead.
\item \emph{Scalar line.} The cloud of $\Mb$ is a dipole, $A^{(2)}_{2,M}=\bar T_{Mk}\,\partial_k(-1/\rho)$,  
\begin{equation}
W_\phi=\frac{4\pi}{g_3^2}\sum_{M=5,6}\bar T_{Mk}\,T_{Mj}\;\partial_j\partial_k\Big(-\frac1r\Big),
\end{equation}
the dipole--dipole interaction, with the dipoles of \eqref{eq:multiplet}.
\end{itemize}

Summing the pairings gives the following polynomial identity in the eight Grassmann variables, at every nonzero separation:

\begin{equation}
W_{\rm bos}(\vr)+W_\psi+W_\phi=W_{\rm bos}(\vr+\vec s\,),\qquad
s^k=-\frac12\,\varepsilon_{AB}\,\theta^{A\,T}\mathsf N^{(+)T}_k\,C\,(\Gamma^4-\Gamma^{123})\,\bth^B
\label{eq:shiftderived}
\end{equation}

The fermion line is the first-order term of the Taylor expansion in $\vec s$ and the scalar line is the second-order term. The shift $\vec s$ is independent of $\vr$, is an $SU(2)_R$ singlet, and in a suitable chiral basis it is $2i\,\theta^A\vec\sigma\bth_A$. The factor $2i$ reflects the microscopic normalization of the fermionic collective coordinates. With the measure convention of Section~\ref{sec:n1sym}, each $R$-index contributes $(2i)^2\nabla^2=-4\nabla^2$, giving the factor $16$ for two species. The change to the geometric coordinates of \eqref{eq:berezin4} includes the corresponding Berezin Jacobian. The component pairings thus derive the super-separation used in Section~\ref{sec:n2sym}.

In geometric coordinates, write $b_A^i=\theta^A\sigma^i\bth_A$. The nonzero vertices in $-V(\vr_s)+V(r)$ are the single-pair terms $-b_A^i\partial_iV$ and the mixed term $-b_1^ib_2^j\partial_i\partial_jV$, identified with dipole exchange by \eqref{eq:dipole}. Same-$R$ quadratic vertices and the cubic and quartic Taylor vertices of $V$ contain derivative traces and vanish for $r>0$, where $\nabla^2V=0$. Four single-pair factors, two single-pair factors and one mixed factor, or two mixed factors saturate all modes. In microscopic normalization their sum is
\begin{equation}
\begin{split}
\int\dd^4\theta\,\dd^4\bth\;e^{W}
&=16\Big[(\partial_iV\partial_iV)^2-4\,\partial_iV\partial_jV\partial_i\partial_jV+2(\partial_i\partial_jV)^2\Big]e^{-V} \\
&=16\,(\nabla^2)^2e^{-V},
\end{split}
\label{eq:explicit}
\end{equation}
with $V=-8\pi/(g_3^2r)$.
The three invariants are the fermionic, mixed and scalar channels, with coefficients $16:-64:32$.

For the magnetic bion $[M_1\Mb_2]$, the second constituent has the opposite holonomy and magnetic charges. The corresponding source pairing changes sign, $W\to-W$, and the interaction is repulsive, $V=+c/r$ with $c=8\pi/g_3^2$. Then the three classes integrate to
\begin{equation}
16\,\Big(\frac{96\pi}{c}-\frac{192\pi}{c}+\frac{96\pi}{c}\Big)=0 .
\end{equation}

The component pairings use the leading Abelian tails and omit exponentially small charged-field overlap corrections. Within that kernel the relative weights are fixed by the action, and the integrated cancellation is exact. The neutral-sector continuation is specified in Section~\ref{sec:n1sym}.

\section{The \texorpdfstring{$\N=4$}{N=4} monopole multiplet and component pairings}
\label{app:n4-components}

This appendix derives the long-range fields and their relative exchange normalization used in Section~\ref{sec:n4}. The physical source mechanisms and all fifteen exchange diagrams remain in the main text. We use the microscopic fermionic coordinates for the component calculation and give their conversion to the geometric normalization of \eqref{eq:n4-berezin}.

\subsection{The component action and monopole fields}
\label{app:n4-fields}

The local zero-mode action is ten-dimensional SYM reduced to three dimensions \cite{BSS77},
\begin{equation}
 S=\frac1{g_3^2}\int\dd^3x\,
 \Big[\frac14F^a_{MN}F^a_{MN}
 +\frac12\psi^{aT}C\Gamma^M(D_M\psi)^a\Big],
 \qquad M=1,\ldots,10.
 \label{eq:n4-component-action}
\end{equation}
Here $A_4=\Phi$ is the holonomy, $A_5,\ldots,A_{10}$ are the six additional scalars, and $\psi$ is a chiral sixteen-component spinor with $\Gamma_{11}\psi=\psi$, treated as complex in Euclidean signature. We use $32\times32$ Dirac matrices and $C=\Gamma^1\Gamma^3\Gamma^5\Gamma^7\Gamma^9$, with $C\Gamma^M$ symmetric on chiral spinors. The supersymmetry transformations are
\begin{equation}
 \delta A_M=-\epsilon^TC\Gamma_M\psi,
 \qquad
 \delta\psi=\frac12F_{MN}\Gamma^{MN}\epsilon.
 \label{eq:n4-component-susy}
\end{equation}
For the monopole, $\frac12F_{MN}\Gamma^{MN}=F_{k4}\mathsf N_k$, with $\mathsf N_k$ defined as in Appendix~\ref{sec:norm}, annihilates eight chiral spinors. The eight broken directions supply the fermionic collective coordinates $\theta$ on $M$ and $\bth$ on $\Mb$. In the basis \eqref{eq:clifford-basis}, they obey $\Gamma^{1234}\theta=-\theta$ and $\Gamma^{1234}\bth=\bth$.

Expanding the finite transformation $e^{\delta_\theta}$ by Grassmann degree gives
\begin{equation}
 A_M^{(n)}=-\frac1n\theta^TC\Gamma_M\psi^{(n-1)},
 \qquad
 \psi^{(n)}=\frac1{2n}\big[F_{MN}[A]\big]_{n-1}
                \Gamma^{MN}\theta.
 \label{eq:n4-recursion}
\end{equation}
The bracket selects the homogeneous Grassmann component of the full field strength, including commutators. The recursion starts from $\psi^{(1)}=F_{k4}\mathsf N_k\theta$. At zeroth order the self-dual monopole field $F^+$ has Coulomb potentials proportional to $1/\rho$. The leading Abelian fields at subsequent orders are
\begin{equation}
 \begin{array}{ccl}
 \theta^1:&\lambda^{(1)}&\sim\partial(1/\rho),\\
 \theta^2:&A_{5,\ldots,10}^{(2)}&\sim\partial(1/\rho),\\
 \theta^3:&\bar\lambda^{(3)}&\sim\partial^2(1/\rho),\\
 \theta^4:&A_{1,\ldots,4}^{(4)}&\sim\partial^2(1/\rho).
 \end{array}
 \label{eq:n4-leading-tails}
\end{equation}
For bosons these falloffs refer to potentials, and for fermions to the spinor fields. The fourth-order field strength is anti-self-dual. Higher orders do not contribute to the leading Abelian harmonic tails used in the separated-core calculation; no truncation of the full non-Abelian core solution is assumed.

The coefficients of these leading tails can be kept explicit. Put
$h(\rho)=-1/\rho$ and let $I=5,\ldots,10$ label the additional scalars.
For a self-dual constituent the recursion gives
\begin{equation}
\begin{aligned}
 T_{Ii}&=-\frac12\theta^TC\Gamma_I\mathsf N_i^{(+)}\theta,
 & A_I^{(2)}&=T_{Ii}\partial_i h,\\
 U_{ij}&=\frac13\Gamma^{iI}\theta\,T_{Ij},
 &\psi^{(3)}&=U_{ij}\partial_i\partial_jh,\\
 Q_{\mu ij}&=-\frac14\theta^TC\Gamma_\mu U_{ij},
 &A_\mu^{(4)}&=Q_{\mu ij}\partial_i\partial_jh.
\end{aligned}
\label{eq:n4-tail-coefficients}
\end{equation}
Here $\mu=1,\ldots,4$. The antimonopole coefficients are obtained with
$\mathsf N^{(+)}\to\mathsf N^{(-)}$ and $\theta\to\bth$ and are denoted
by bars. These formulas retain the leading Abelian tails of the finite
supersymmetry transformation. For the cubic fermion define the spinor-valued
dipole coefficient $L_j$ through the following identity for an auxiliary three-vector $p$:
\begin{equation}
 \Gamma^kp_k U_{ij}p_ip_j=p^2L_jp_j,
 \qquad L_j=\Gamma^jU_{jj}\quad\hbox{(no sum in the second equality)}.
 \label{eq:n4-cubic-source}
\end{equation}
With the constituent placed at the origin, $\Gamma^k\partial_k\psi^{(3)}=4\pi L_j\partial_j\delta^3(x)$,
using $\nabla^2h=4\pi\delta^3(x)$. This identifies the localized fermionic
dipole source and fixes its normalization.

The finite supersymmetry transformation generates the coupled field-equation expansion on the monopole background. Its lowest orders identify the physical sources as follows. At order $\theta^2$, the Yukawa sources generate the six scalar clouds, while the sources of $A_1,\ldots,A_4$ vanish. This is the extension of the scalar-response calculation in Appendix~\ref{sec:norm}. At order $\theta^3$, the Dirac equation contains $\Gamma^M[A_M^{(2)},\psi^{(1)}]$, of the same order as its kinetic term. Its commutator requires a charged component and forms the core source in \eqref{eq:n4-fermion-source}. At order $\theta^4$, the gauge and holonomy equations contain both the fermion current and the scalar current,
\begin{equation}
 j_{\nu,\mathrm f}^{(4)a}\;\propto\;
 \varepsilon_{abc}\,\psi^{(1)bT}C\Gamma_\nu\psi^{(3)c},
 \qquad
 j_{\nu,\mathrm s}^{(4)}\;\propto\;
 \sum_{M=5}^{10}[A_M^{(2)},D_\nu A_M^{(2)}],
 \quad \nu=1,\ldots,4.
 \label{eq:n4-fourth-order-currents}
\end{equation}
Both currents must be retained. The six additional scalar equations at this order are satisfied with $A_{5,\ldots,10}^{(4)}=0$. Outside the core, commutators involving charged fields are exponentially suppressed, leaving the harmonic fields in \eqref{eq:n4-leading-tails}.

The exchanged fields select the completely antisymmetric $SU(4)_R$ channel of the corresponding zero-mode cluster. Grassmann antisymmetry then symmetrizes its spinor indices. For the three-coordinate cluster this is a symmetric three-spinor source tensor, transforming with spin $\tfrac32$ under spatial rotations, whose dipole coupling to the spin-$\tfrac12$ field is consistent with the explicit recursion. This concerns the transformation of the source; it does not introduce a spin-$\tfrac32$ monopole particle. Likewise, the quadrupole is a rank-two moment. The multipole structure in \eqref{eq:n4-leading-tails} follows from the component solution and its projection, rather than from localization or zero-mode counting alone.

\subsection{Pairings and collective-coordinate normalization}
\label{app:n4-pairings}

The pairings follow Appendix~\ref{sec:norm}, with a plus sign for $A_4,\ldots,A_{10}$ and $\psi$, and a minus sign for the magnetic field. The magnetic pairing is evaluated through its scalar magnetic potential, consistently with the dual-photon source convention. Contact terms at coincident cores are excluded from the separated-constituent kernel; a vector-potential calculation must use the same distributional prescription.

Only the diagonal pairings $(\theta^n,\bth^n)$ survive. In particular, the Coulomb field of $M$ and the fourth-order quadrupole of $\Mb$ have the same self-duality, so their holonomy and magnetic exchanges cancel by the BPS no-force condition. In the diagonal fourth-order pairing the two contributions instead add, as in the Coulomb pairing. For the attractive $M\Mb$ reference pair, the source prescription gives
the following pairings, with $h=-1/r$, $c=8\pi/g_3^2$ and all derivatives
taken with respect to the separation:
\begin{equation}
\begin{aligned}
 W_{11}&=\frac c2(\mathsf N_i^{(+)}\theta)^TC
             (\Gamma^4-\Gamma^{123})\bth\,\partial_i h,\\
 W_{22}&=\frac c2T_{Ii}\bar T_{Ij}\,\partial_i\partial_jh,\\
 W_{33}&=-\frac c2U_{ij}^TC\bar L_k\,
                    \partial_i\partial_j\partial_kh,\\
 W_{44}&=-cQ_{4ij}\bar Q_{4kl}\,
                    \partial_i\partial_j\partial_k\partial_lh.
\end{aligned}
\label{eq:n4-explicit-pairings}
\end{equation}
The last line includes the equal holonomy and magnetic contributions.
The derivative of the localized cubic-fermion source accounts for the
minus sign in $W_{33}$. Substituting \eqref{eq:n4-tail-coefficients} and
contracting the Clifford matrices gives
\begin{equation}
\begin{aligned}
 W_{nn}&=\frac1{n!}(\vec s\cdot\nabla)^n\frac c r,
 \qquad n=1,\ldots,4,\\
 s^i&=-\frac12\theta^T\mathsf N_i^{(+)T}C
                      (\Gamma^4-\Gamma^{123})\bth.
\end{aligned}
\label{eq:n4-pairing-shift}
\end{equation}
This establishes the polynomial identity in the sixteen Grassmann variables:
\begin{equation}
 W_{\rm bos}(\vr)+\sum_{n=1}^{4}W_{nn}
 =W_{\rm bos}(\vr+\vec s\,),
 \qquad W_{\rm bos}(\vr)=\frac{8\pi}{g_3^2r}.
 \label{eq:n4-derived-shift}
\end{equation}
The shift $\vec s$ is independent of $\vr$ and bilinear in $\theta$ and $\bth$. Thus the component calculation recovers the super-separation; it is not assumed in constructing the sources.

The Taylor expansion of the harmonic Coulomb interaction stops at fourth order away from the origin. A fifth factor of $\vec s$ repeats an $R$-index, giving a contracted pair of derivatives and hence $\nabla^2(1/r)=0$. The top component of $s^{i_1}\cdots s^{i_8}$ is proportional to the symmetrized product of four Kronecker deltas. In the microscopic normalization this gives
\begin{equation}
 \int\dd^8\theta\,\dd^8\bth\;e^W
 =256\,(\nabla^2)^4e^{W_{\rm bos}}.
 \label{eq:n4-microscopic-berezin}
\end{equation}
In a two-component basis the shift is $s^i=2i\sum_{A=1}^4\theta^A\sigma^i\bth_A$. With the measure convention of Section~\ref{sec:n1sym}, each $R$-index contributes $-4\nabla^2$, giving the common factor $(-4)^4=256$. The change to geometric coordinates absorbs it together with the Berezin Jacobian; in \eqref{eq:n4-channel-cancellation} these normalization factors are included in $\mathcal K_4$.

For the magnetic bion the corresponding source pairing changes sign, as in Appendix~\ref{sec:norm}, and $V=+c/r$, with $c=8\pi/g_3^2$. The diagonal exchanges give the four propagator structures of \eqref{eq:n4-exchange-propagators}. Expanding their exponential and taking its top component produces the fifteen partitions displayed in Fig.~\ref{fig:n4diagrams}. In geometric normalization, the $(4,4)$ diagram gives $8(\partial_i\partial_j\partial_k\partial_lV)^2=20160c^2/r^{10}$. The magnitudes of the $(4,3,1)$, $(4,2,2)$ and $(3,3,2)$ weights are $23040$, $10368$ and $6912$; they share the negative sign of the $k=3$ class and sum to $40320$. These exchanges are absent in $\N=2$, whose leading multiplet stops at the scalar cloud.

\clearpage

\bibliographystyle{utphys}
\bibliography{supermoduli}
\end{document}